\documentclass[trackchanges,twocolumn]{aastex702}

\usepackage[encapsulated]{CJK}

\newcommand{\foxy}{\texttt{FOXY}}
\newcommand{\weave}{\texttt{weave}}
\newcommand{\drizzle}{\texttt{drizzle}}

\usepackage{mathrsfs}
\usepackage{amsmath}
\usepackage{rotate}

\usepackage[dvipsnames]{xcolor}
\usepackage{soul}

\begin{document}

\title{Undermassive Host Galaxies in Three $z\sim7.5$ Quasars from Information-Preserving Resampled JWST Imaging}

\author[0000-0003-4247-0169]{Yichen Liu (\begin{CJK}{UTF8}{gbsn}\upshape刘亦辰\end{CJK})}
\affiliation{Steward Observatory, University of Arizona, 933 North Cherry Avenue, Tucson, AZ 85721, USA}
\email[show]{yichenliu@arizona.edu}

\author[0000-0003-3310-0131]{Xiaohui Fan}
\affiliation{Steward Observatory, University of Arizona, 933 North Cherry Avenue, Tucson, AZ 85721, USA}
\email{xfan@arizona.edu}

\author[0000-0001-5287-4242]{Jinyi Yang}
\affiliation{Department of Astronomy, University of Michigan, 1085 S. University Ave., Ann Arbor, MI 48109, USA}
\email{jyyangas@umich.edu}

\author[0000-0003-3234-7247]{Tod Lauer}
\affiliation{NSF National Optical-Infrared Astronomy Research Laboratory, 950 North Cherry Avenue, Tucson, AZ 85719, USA} 
\email{}

\author[0000-0002-7633-431X]{Feige Wang}
\affiliation{Department of Astronomy, University of Michigan, 1085 S. University Ave., Ann Arbor, MI 48109, USA}
\email{}

\author[0000-0002-2931-7824]{Eduardo Ba\~nados}
\affiliation{Max-Planck-Institut f\"ur Astronomie, K\"onigstuhl 17, D-69117 Heidelberg, Germany} 
\email{}

\author[0000-0003-4924-5941]{Maria Pudoka}
\affiliation{Steward Observatory, University of Arizona, 933 North Cherry Avenue, Tucson, AZ 85721, USA}
\email{}

\author[0000-0002-5367-8021]{Minghao Yue}
\affiliation{Steward Observatory, University of Arizona, 933 North Cherry Avenue, Tucson, AZ 85721, USA}
\email{}

\author[0000-0003-3307-7525]{Yongda Zhu}
\affiliation{Steward Observatory, University of Arizona, 933 North Cherry Avenue, Tucson, AZ 85721, USA}
\email[]{yongdaz@arizona.edu}



\author[0000-0002-3173-1098]{Hyunseop Choi}
\affiliation{Department of Astronomy, University of Michigan, 1085 S. University Ave., Ann Arbor, MI 48109, USA}
\email{}

\author[0000-0002-7898-7664]{Thomas Connor}
\affiliation{Center for Astrophysics $\vert$\ Harvard\ \&\ Smithsonian, 60 Garden St., Cambridge, MA 02138, USA}
\email{thomas.connor@sao.si.edu}

\author[0000-0003-2895-6218]{Anna-Christina Eilers}
\affiliation{MIT Kavli Institute for Astrophysics and Space Research, Massachusetts Institute of Technology, Cambridge, MA 02139, USA}
\email{}

\author[0000-0003-4176-6486]{Linhua Jiang}
\affiliation{Department of Astronomy, School of Physics, Peking University, Beijing 100871, China}
\affiliation{Kavli Institute for Astronomy and Astrophysics, Peking University, Beijing 100871, China}
\email{}

\author[0000-0003-1470-5901]{Hyunsung D. Jun}
\affiliation{Department of Physics, Northwestern College, 101 7th Street SW, Orange City, IA 51041, USA} 
\affiliation{School of Physics, Korea Institute for Advanced Study, 85 Hoegiro, Dongdaemun-gu, Seoul 02455, Republic of Korea}
\email{}

\author[0000-0002-6221-1829]{Jianwei Lyu (\begin{CJK}{UTF8}{gbsn}\upshape吕建伟\end{CJK})}
\affiliation{Steward Observatory, University of Arizona, 933 North Cherry Avenue, Tucson, AZ 85721, USA}
\email{jianwei@arizona.edu}

\author[0000-0001-6434-7845]{Madeline A. Marshall}
\affil{Los Alamos National Laboratory, Los Alamos, NM 87545, USA}
\email{}

\author[0000-0001-9191-9837]{Marianne Vestergaard}
\affiliation{DARK, The Niels Bohr Institute, University of Copenhagen, Jagtvej 155, DK-2200 Copenhagen N, Denmark}
\affiliation{Steward Observatory, University of Arizona, 933 North Cherry Avenue, Tucson, AZ 85721, USA}
\email{}

\author[0000-0003-4793-7880]{Fabian Walter}
\affiliation{Max-Planck-Institut f\"ur Astronomie, K\"onigstuhl 17, D-69117 Heidelberg, Germany} 
\email{walter@mpia.de}

\author[0000-0003-0643-7935]{Julien Wolf}
\affiliation{European Southern Observatory, Karl-Schwarzschild-Str. 2, D-85748 Garching bei M\"unchen, Germany} 
\email{}

\author[0000-0002-0123-9246]{Huanian Zhang (\begin{CJK*}{UTF8}{gkai}\upshape张华年\end{CJK*})}
\affiliation{Department of Astronomy, Huazhong University of Science and Technology, Wuhan, Hubei 430074, China}
\affiliation{Hubei Fundamental Research Center for Physics, Wuhan, Hubei 430074, China}
\affiliation{Hubei Key Laboratory of Gravitation and Quantum Physics, Huazhong University of Science and Technology, Wuhan, Hubei 430074, China}
\email{}

\author[0000-0002-2420-5022]{Zijian Zhang}
\affiliation{Department of Astronomy, School of Physics, Peking University, Beijing 100871, China}
\affiliation{Kavli Institute for Astronomy and Astrophysics, Peking University, Beijing 100871, China}
\affiliation{Kavli Institute for Cosmology, University of Cambridge, Madingley Road, Cambridge, CB3 0HA, UK}
\affiliation{Cavendish Laboratory - Astrophysics Group, University of Cambridge, 19 JJ Thomson Avenue, Cambridge, CB3 0HE, UK}
\email{}

\author[0000-0002-3983-6484]{Siwei Zou}
\affiliation{Chinese Academy of Sciences South America Center for Astronomy, National Astronomical Observatories, CAS, Beijing 100101, China}
\affiliation{Departamento de Astronom\'ia, Universidad de Chile, Casilla 36-D, Santiago, Chile}
\email{}

\begin{abstract}

We present multi-band JWST/NIRCam and MIRI observations of the host galaxies of three luminous quasars at $z\sim7.5$. Our imaging analysis utilizes \weave, a newly developed information-preserving Fourier-based reconstruction algorithm for combining multiple dithered observations. The method reconstructs both quasar images and empirical point spread function models while preserving sharp structures of the point spread function that are critical for high-contrast image decomposition. Before point spread function subtraction and modeling, the empirical point spread function model is transferred to the quasar position using the Space Telescope Point Spread Function wavefront model to mitigate point spread function mismatch. In J1342+0928, all wavebands except F090W show clear evidence for extended, clumpy continuum emission from the quasar host. For J1007+2115 and J0313$-$1806, three NIRCam wavebands exhibit compact flux excesses around the quasar centers after point spread function subtraction. Using a template-scaled host-galaxy spectral energy distribution, we infer stellar masses of $\log(M_\star/M_\odot)=10.17^{+0.17}_{-0.26}$ for J1007+2115, $10.09^{+0.10}_{-0.14}$ for J0313$-$1806, and $9.66^{+0.14}_{-0.20}$ for J1342+0928, with an additional systematic uncertainty of $\sim0.3$~dex from the template. 
Given their H$\beta$-based black hole masses of $\log(M_{\rm BH}/M_\odot)=9.40$, $9.21$, and $9.0$, respectively, all three quasars lie significantly above the local $M_\mathrm{BH}$--$M_\star$ relation of broad-line active galactic nuclei, suggesting that their central black holes assembled more rapidly than their surrounding stellar populations.
These results support a picture in which luminous quasars at $z\sim7.5$ are powered by massive black holes residing in still-building, comparatively undermassive host galaxies.

\end{abstract}

\keywords{\uat{Galaxies}{573} --- \uat{Cosmology}{343}}


\section{Introduction} \label{sec:intro}

High-redshift quasars provide a direct probe of the early Universe. 
As luminous accreting supermassive black holes (SMBHs) embedded in massive galaxies, they trace the rapid formation of the first billion-solar-mass black holes (BHs), the assembly of their host galaxies, and the ionization state and large-scale structure of the surrounding intergalactic medium (IGM) during the epoch of reionization \citep[e.g.,][]{Fan06, Willott10, Mortlock11, Banados18, Fan23, Yang26}. 
The existence of luminous quasars at $z>7$ already indicates that some SMBHs grew to $\sim10^9\,M_\odot$ within the first $\lesssim700$\,Myr of cosmic history, placing strong constraints on BH seed formation, early accretion physics, and the co-evolution between SMBHs and their host galaxies \citep[e.g.,][]{Volonteri12, Inayoshi20, Wang21}. 
A central question is therefore whether the earliest stellar hosts grew in step with their SMBHs, lying on the same SMBH--galaxy scaling relations that exist in the local Universe, or whether BH growth preceded the assembly of the surrounding galaxy resulting in BH masses above the local relation.
Addressing this question requires direct measurements of the faint host galaxy emission around luminous quasars at the highest accessible redshifts.

With the advent of wide-field optical and near-infrared surveys, including the Sloan Digital Sky Survey (SDSS), the Dark Energy Survey (DES), the VISTA Kilo-degree Infrared Galaxy survey (VIKING), the UKIRT Infrared Deep Sky Survey (UKIDSS), the Panoramic Survey Telescope and Rapid Response System 1 (Pan-STARRS1), Hyper Suprime-Cam (HSC), and the Euclid Wide Survey (EWS), dedicated high-redshift quasar searches have steadily pushed the observational frontier beyond $z=7$ \citep[e.g.,][]{Jiang16, Matsuoka18, Wang18, Yang19, Juodzbalis23, Yang26, Wolf26b}. 
Before the launch of the James Webb Space Telescope (JWST), three notably luminous quasars at $z\simeq7.5$ defined the high-redshift quasar frontier: J1007+2115 at $z=7.5149$ \citep{Yang20}, J0313$-$1806 at $z=7.6423$ \citep{Wang21}, and the UKIDSS Large Area Survey (ULAS) quasar ULAS~J1342+0928 at $z=7.5413$ \citep{Banados18}. 
These quasars were selected from wide-field imaging surveys and confirmed with ground-based optical and near-infrared spectroscopy \citep{Banados18, Yang20, Wang21}. 
The quasars are powered by SMBHs with masses of order $10^9\,M_\odot$ and are bright enough to enable detailed follow-up observations, making them uniquely valuable laboratories for studying the earliest phase of SMBH and galaxy co-evolution. 
At the same time, the extreme luminosities of their active galactic nuclei (AGNs) (e.g. $L_\mathrm{bol}\sim10^{47}\,\mathrm{erg\,s^{-1}}$) make the host galaxies difficult to detect: the stellar light is expected to contribute only a small fraction of the total flux and is strongly blended with the unresolved quasar emission. 
The high angular resolution and infrared sensitivity of JWST now make it possible to revisit these systems and directly test whether their host galaxies are already massive enough to lie on the local $M_\mathrm{BH}$--$M_\star$ relation, or whether they remain undermassive relative to their central black holes.


JWST has enabled the first direct measurements of host galaxies around quasars in the reionization era. By exploiting its unprecedented sensitivity, angular resolution and wavelength coverage, recent studies have begun to separate the faint stellar emission of host galaxies from the dominant AGN light through point spread function (PSF) modeling and multi-component image decomposition \citep[e.g.,][]{Ding23, Yue24, Stone24, Ding25, Silverman25, Stone25, Panebianco26, Ma26}. These observations provide the first opportunity to directly compare the stellar masses of quasar hosts with the masses of their central SMBHs at $z>6$.
For example, \citet{Stone24} studied five luminous quasars at $z\sim6$ and found host galaxy stellar masses in the range of $\sim10^{9.7}$--$10^{10.8}\,M_\odot$, significantly undermassive compared to the local SMBH--host galaxy mass relation. Similarly, \citet{Yue24} identified host galaxies with masses $\gtrsim10^{10}\,M_\odot$ for three out of six quasars at $5.9 < z < 7.1$, finding black-hole-to-host stellar-mass ratios significantly higher than those observed in the local Universe. On the other hand, when targeting fainter quasars with lower black hole masses, \citet{Ding23} detected massive host galaxies of $\sim10^{11}\,M_\odot$ for two quasars at $z\sim6$, and later extended the sample to 11 quasars with stellar masses spanning $\sim10^{9.5}$--$10^{11}\,M_\odot$, consistent with the local relation and comparable to inactive galaxies at similar redshifts \citep{Ding25}. 

In most cases, JWST programs of high-redshift quasar imaging found only a few percent of the host galaxy flux compared to the AGN flux \citep[e.g.][]{Yue24, Ding25}, making them difficult to measure by PSF modeling and image decomposition. 
Thus, to extract the host galaxy flux from the AGN flux, the data must be carefully processed and analyzed.
To mitigate the impact of undersampling, cosmic rays, bad pixels, and saturation,  multiple dithered exposures are usually obtained and are later combined into a single science image. Although this process is straightforward for Nyquist-sampled data, many modern observatories, including the Hubble Space Telescope (HST), JWST, and Roman, operate in a partially undersampled regime because of practical trade-offs among sensitivity, field of view, detector size, and wavelength coverage. For the JWST Near-Infrared Camera (NIRCam),  bandpasses with effective wavelengths below approximately $2\,\mu\mathrm{m}$ in the short-wavelength channel and below $4\,\mu\mathrm{m}$ in the long-wavelength channel are undersampled, causing high-frequency spatial information to be aliased into lower frequencies. The standard JWST Stage 3 pipeline addresses this problem using the \drizzle\ algorithm \citep{Fruchter02,jwst_pipeline}, which reprojects individual exposures onto a finer output grid. The \drizzle\ algorithm provides a robust and widely adopted solution for handling detector defects, cosmic rays, and geometric distortion, but the interpolation inherent in the reprojection process introduces correlated noise, can slightly broaden the effective PSF, and does not always yield a uniquely defined coadded PSF. This issue is particularly important for PSF-sensitive applications such as quasar-host decomposition \citep{Mandelbaum23}. Consequently, \drizzle\ does not formally guarantee an optimal reconstruction of the underlying image.

Fourier-based reconstruction provides an alternative approach that treats aliasing in undersampled data explicitly. \citet{Lauer99} developed a linear Fourier-domain reconstruction for HST's Wide Field and Planetary Camera 2 (WFPC2), demonstrating it on Wide Field Camera (WFC) and Planetary Camera (PC) images, and used the same framework to calibrate intrapixel sensitivity variations in WFPC2 and Near Infrared Camera and Multi-Object Spectrometer (NICMOS) imaging \citep{Lauer99b}. \citet{Rowe11} generalized this idea into an optimal linear image-combination scheme (IMCOM) that accommodates arbitrary dither geometries, geometric distortion, and image-to-image PSF variations; it was developed for weak-lensing measurements with the Wide Field Infrared Survey Telescope (WFIRST, currently named Nancy Grace Roman Space Telescope) and has so far been tested mainly in laboratory emulations \citep{Seshadri13, Shapiro13} and simulations of the Roman High Latitude Imaging Survey \citep{Hirata24}. Adopting these methods to JWST/NIRCam requires careful treatment of the instrument's wavelength-dependent undersampling and complex, spatially varying PSF, particularly for high-contrast PSF subtraction. We discuss these challenges and our reconstruction strategy in Section~\ref{sec:challenges}.

In this work, we analyze the host galaxies of three luminous quasars at $z\sim7.5$, J1007+2115 ($z=7.5149$), J0313$-$1806 ($z=7.6423$), and J1342+0928 ($z=7.5413$), using JWST/NIRCam and Mid-Infrared Instrument (MIRI) imaging from Cycle~1 General Observer (GO) program \citep[GO~1764, ][]{Fan21} and additional Cycle~3 NIRCam observations of J0313$-$1806 \citep[GO~5221, ][]{Pudoka24}. These data provide a unique opportunity to probe the AGN--host galaxy connection near the current high-redshift quasar frontier, while also serving as a testbed for image reconstruction under the challenging observing conditions of JWST. As part of this work, we utilize a new method for reconstructing dithered images, \weave. A summary of the implementation of \weave\ is included in this paper, while a detailed mathematical derivation and technical methodology will be presented in a subsequent paper.


This paper is structured as follows. In Section~\ref{sec:observation}, we describe the JWST/NIRCam and MIRI observations, the data calibration, and the supplementary archival PSF-star sample. In Section~\ref{sec:dither}, we introduce \weave, compare it with \drizzle\ on the science data, and describe the construction of the empirical PSF models, including the transfer of field stars using Space Telescope PSF (\texttt{STPSF}) to the quasar position, as well as the reconstruction of the quasar images. In Section~\ref{sec:host}, we present the joint AGN and host-galaxy fitting, the host-galaxy photometry, and the template-scaled stellar masses. In Section~\ref{sec:discussion}, we discuss the implications for black-hole and host-galaxy growth at $z\sim7.5$, compare our results with Atacama Large Millimeter/submillimeter Array (ALMA) and JWST Near-Infrared Spectrograph (NIRSpec) integral field unit (IFU) observations, examine the extended structure of J1342+0928, and assess the systematic limitations of the PSF subtraction. We summarize our conclusions in Section~\ref{sec:conclusion}. Appendix~\ref{app:comparison} compares \weave\ and \drizzle\ on simulated data, and Appendix~\ref{sec:decomposition} presents the full multi-wavelength decomposition results.

Throughout this work, we adopt a flat $\Lambda$CDM cosmology with $H_0=70\,\mathrm{km\,s^{-1}\,Mpc^{-1}}$, $\Omega_\mathrm{m}=0.3$, and $\Omega_\Lambda=0.7$. All magnitudes are given in the AB system.

\section{OBSERVATION}\label{sec:observation} 

\subsection{NIRCam Imaging of the three quasars}

The basic properties of the three quasars are summarized in Table~\ref{tab:info}. The primary science data are drawn from the JWST program GO~1764 \citep{Fan21}, which targets the quasars J1007+2115, J0313$-$1806, and J1342+0928. The NIRCam images were obtained on May 10 2023, December 16 2022, and February 16 2023, respectively. 
The imaging was conducted using a set of filters (F090W, F115W, F250M, F360M, and F430M) selected to provide robust spectral energy distribution (SED) coverage, with total exposure times ranging from 2802 to 3768\,sec. All observations were performed using the FULL array with the SHALLOW4 readout pattern, with the targets placed on module~B.
We adopted the INTRAMODULEX dither pattern, consisting of three primary dithers combined with three subpixel offsets, yielding a total of nine exposures per filter (except for F090W, which includes 18 exposures).

For J0313$-$1806, we incorporate additional JWST/NIRCam imaging from GO~5221 \citep{Pudoka24}, a slitless spectroscopic program with the F444W filter in the long-wavelength (LW) channel, targeting the massive galaxy protocluster anchored by this quasar. 
The associated short-wavelength (SW) channel imaging was obtained in the F115W and F200W filters, with the source appearing at different locations across the detector. Since GO 1764 already provides enough dedicated exposure time for F115W, we only use F200W data in this work.
A total of 24 valid exposures containing the quasar are available. These exposures are distributed across the NRCA1, NRCA2, NRCB3, and NRCB4 detectors, following the primary INTRAMODULEX dither pattern and organized into four groups, each with a six-point dither sequence that provides subpixel shifts. This program provides $24\times987.8\,\mathrm{sec}$ exposure and was obtained using the MEDIUM2 readout pattern.

We calibrate our NIRCam data using the \texttt{unfold\_JWST} \citep{Wang23} pipeline to produce Stage 2 science images, which uses Calibration Reference Data System (CRDS) version 11.16.21 and \texttt{jwst\_1088.pmap}. The stage-3-equivalent  procedure that combines the quasar cutouts into one oversampled mosaic will be explained in Section~\ref{sec:dither}.


\begin{deluxetable*}{ccccr}
\tablecaption{Basic properties of the three $z\sim7.5$ quasars and the derived host-galaxy stellar masses\label{tab:info}}
\tablehead{
\colhead{\shortstack{Quasar\\(1)}} &
\colhead{\shortstack{[C II] redshift\\(2)}} &
\colhead{\shortstack{$M_\mathrm{1450}$\\(3)}} &
\colhead{\shortstack{$\log(M_\mathrm{BH}/M_\odot)$\\(4)}} &
\colhead{\shortstack{$\log(M_\star/M_\odot)$\\(5)}}
}
\startdata
J1007+2115   &  7.5149$\pm$0.0004 & $-$26.66$\pm$0.07 & $9.40^{+0.03}_{-0.04}$ & $10.17^{+0.17}_{-0.26}$\\
J0313$-$1806 &  7.6423$\pm$0.0013 & $-$26.13$\pm$0.05 & $9.21\pm0.03$ & $10.09^{+0.10}_{-0.14}$\\
J1342+0928   &  7.5413$\pm$0.0007 & $-$26.76$\pm$0.04 & $9.0\pm0.5$ & $9.66^{+0.14}_{-0.20}$\\
\enddata
\tablecomments{
Summary of the basic properties and measurements of the three quasars analyzed in this work. The values of [C II] redshifts are adopted from \citet{Yang20}, \citet{Wang21}, and \citet{Venemans17}. $M_\mathrm{1450}$ is adopted from \citet{Yang20}, \citet{Wang21}, and \citet{Banados18}. The single-epoch virial black-hole mass estimates based on the broad H$\beta$ emission line, $\log(M_\mathrm{BH}/M_\odot)$, are adopted from \citet{Liu24}, \citet{Wolf26}, and \citet{Trefoloni25}, respectively. For J1007+2115, we adopt the higher of the two H$\beta$-based mass estimates reported by \citet{Liu24}, as discussed in Section~\ref{sec:discussion}. The stellar masses, $\log(M_\star/M_\odot)$, are derived in this work from the host-galaxy measurements.
The quoted $M_\mathrm{BH}$ uncertainties for J1007+2115 and J0313$-$1806 are measurement uncertainties only and do not include the intrinsic scatter of the virial calibrations ($\sim0.5$ and $\sim0.45$\,dex, respectively), whereas the uncertainty for J1342+0928 represents the typical systematic uncertainty of the adopted virial calibration.
The quoted $M_\star$ uncertainties are statistical only; the uncertainty in the stellar mass of the J1120+0641 template \citep{Marshall25} would add a systematic uncertainty of $^{+0.26}_{-0.27}$\,dex common to all three quasars, and differences in mass-to-light ratio between the template and our targets are not included.
}
\end{deluxetable*}

\subsection{Supplemental NIRCam Imaging for PSF Stars}\label{sec:supplemental}

 We did not use the dedicated PSF star observations in the field because they are observed at the upper-right corner of the detector, instead of the detector position of the quasars, with lower data quality. 
Instead, we construct our PSF model by choosing the field stars based on catalog search and visual inspections. For the filters with insufficient field stars, we supplement the PSF model construction with additional archival stars from other JWST/NIRCam observation programs. 

To obtain these supplementary observations, we query the Mikulski Archive for Space Telescopes (MAST) for NIRCam exposures in each band taken within $\pm2$ months of the corresponding quasar observation. This window is chosen empirically to limit temporal changes in the telescope wavefront, although the observed PSF variation within it is small, and it already provides a sufficient number of stars in heavily used filters such as F115W. To reduce computational cost, we directly use the calibrated Stage~2c products (\texttt{*\_crf}) from the standard JWST pipeline (v1.18). The standard pipeline suppresses $1/f$ noise less effectively than \texttt{unfold\_JWST}, but this effect is mitigated by stacking a large number of stars. The PSF star selection, the correction for the field-dependent PSF, and the construction of the oversampled PSF model are described in Section~\ref{sec:dither}.

\subsection{MIRI Imaging}

MIRI/F560W imaging data were obtained as part of GO~1764 with the aim of detecting H$\alpha$ emission. The observations were carried out using a four-point dither pattern for each quasar, with an exposure time of $4\times1262\,\mathrm{sec}$. In addition, during MIRI Medium Resolution Spectrometer (MRS) background observations, the MIRI imaging channel was operated simultaneously, occasionally covering the quasar field. This provides an additional six exposures of J1007+2115 with an exposure time of $6\times621\,\mathrm{sec}$. All data were obtained using the FASTR1 readout pattern and reduced with the JWST pipeline (v1.12).


\section{Reconstruction of PSFs and Quasar Images from Undersampled Data}\label{sec:dither}

\subsection{Reconstruction Challenges for band-limited undersampled JWST/NIRCam images}
\label{sec:challenges}

The most widely adopted solution for combining dithered images is the \texttt{drizzle} algorithm \citep{Fruchter02,Bushouse22}. \texttt{drizzle} is robust and flexible, accommodating bad pixels, cosmic rays, geometric distortion, and non-ideal dither patterns. For high-contrast quasar-host measurements, however, the objective is not only to produce a visually sharp image but also to reconstruct the quasar and empirical PSF models with mutually consistent effective PSFs. The output of \drizzle\ depends on choices such as the kernel type, size, and output grid. These choices can introduce correlated noise and broaden or reshape the effective PSF, while not explicitly separating the Fourier aliases produced by undersampling. Such effects become important when the host-galaxy signal represents only a small fraction of the AGN flux and spatially overlaps the diffraction structure.

Beyond \drizzle, several methods have been developed to treat undersampling and aliasing more explicitly. \citet{Lauer99} introduced a linear Fourier-domain formalism in which multiple undersampled exposures with distinct subpixel phases are combined to separate aliased Fourier components and recover images at Nyquist sampling. This method is useful for band-limited images, whose signal spatial frequency is limited by the aperture. \citet{Rowe11} developed a more general optimal linear image-combination framework that accommodates arbitrary image rotations and geometric-distortion-induced changes in the pixel geometry, while explicitly controlling the trade-off between output fidelity and noise. Iterative multi-exposure methods have also been developed to suppress aliasing while performing PSF deconvolution \citep{Wang22,Wang24}.

However, applying these methods to JWST/NIRCam data presents additional challenges. The segmented primary mirror and complex pupil geometry produce a PSF containing sharp diffraction spikes, secondary structures in light distribution, and appreciable high-frequency power \citep{Perrin12,Perrin14}. Meanwhile, the detector pixel scale leaves many images obtained with these NIRCam filters partially undersampled, particularly at shorter wavelengths. When the image contains spatial-frequency power above the detector Nyquist frequency, that power is folded into the sampled frequency range. The recovered image is consequently sensitive to the available dither-phase coverage, subpixel registration, geometric distortion, and noise. These small registration errors or incomplete separation of overlapping Fourier replicas can amplify noise and produce axis-aligned ringing (``aliasing'') around bright point sources. These artifacts also arise when the reconstruction attempts to recover spatial-frequency modes that are only weakly constrained by the available samples, allowing astrometric errors and photon noise to be amplified.

\subsection{An information-preserving reconstruction algorithm}

The combination of higher-order aliasing, non-ideal dither sampling, geometric distortion, and noise amplification motivates a reconstruction approach tailored to practical observing conditions. In the following section, we introduce the \weave\ methodology \footnote{https://github.com/Chisen-Lupus/weave}, which extends the Fourier-based framework of \citet{Lauer99} to address these requirements.

In \weave, individual dithered exposures are treated as measurements of a common underlying band-limited image observed at different detector positions. The method reconstructs an oversampled image directly from these measurements, rather than first resampling each exposure onto a common spatial grid. This approach is designed to preserve the high-frequency PSF structure that is essential for quasar--host decomposition.
By operating directly in the Fourier domain and solving for the underlying band-limited image from all available dithered exposures simultaneously, it can reconstruct oversampled images with minimal information loss and nearly ideal resampling fidelity. A benchmark of this method is illustrated in Appendix~\ref{app:comparison}. This approach enables the recovery of fine PSF structures while avoiding many of the interpolation artifacts and correlated-noise effects introduced by conventional image-combination methods.

A key feature of \weave\ is its ability to accommodate the complexities of real JWST observations without sacrificing the rigor of the original linear reconstruction formalism. In particular, it naturally supports non-ideal dither positions, non-integer output sampling, geometric distortion across the detector (e.g. the complex Generalized World Coordinate System (GWCS) transform), and per-pixel uncertainty weighting from the calibrated exposures (e.g. weights derived from the ERR array). We apply the same \weave\ reconstruction to the quasar images and empirical PSF-star cutouts, placing both on a common oversampled grid and ensuring consistent sampling for the subsequent PSF subtraction. A full mathematical description and validation of \weave\ will be presented by Liu et al. (in preparation).

\begin{figure}[htp!]
    \centering
    \includegraphics[width=1\linewidth]{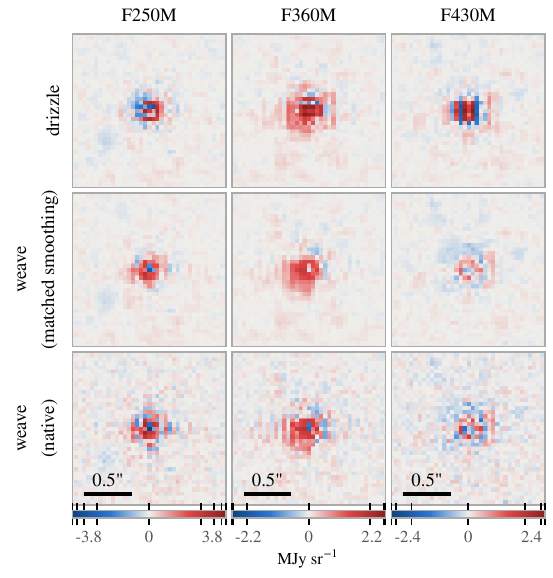}
    \caption{
    Comparison of the PSF-subtraction residuals of J0313$-$1806 obtained from images combined using \drizzle\ and \weave, shown for F250M, F360M, and F430M filters. The images are in units of MJy\,sr$^{-1}$ and are displayed with an arcsinh stretch. First row: both the quasar and PSF-model images are combined using \drizzle. Second row: the native \weave\ reconstructions convolved with a Gaussian kernel of $\sigma=0.7$ output pixels, which approximately matches the effective smoothing and short-range pixel correlation of the \drizzle\ products. Third row: the native \weave\ reconstructions without additional smoothing. No host emission is detected in F430M, so the residuals in that column reflect the noise and PSF-mismatch level of each reconstruction.
 \label{fig:compare_driz_weave}
    }
\end{figure}

Figure~\ref{fig:compare_driz_weave} compares the residual images of J0313$-$1806 after PSF subtraction, with both the quasar and the PSF model reconstructed using \drizzle\ and using \weave. Because \drizzle\ introduces correlated noise and smooths the background, its residuals appear less noisy than the native \weave\ reconstructions. For a fair comparison, we also smooth the \weave\ residuals to approximately match the effective smoothing of \drizzle. The \drizzle\ residuals near the quasar center are dominated by correlated noise that obscures any faint extended emission, whereas the \weave\ residuals resolve the extended structure close to the point source more clearly. Even in F430M, where no host emission is detected, the \drizzle\ residuals still show coherent fluctuations, whereas the \weave\ residuals are substantially smaller.
A full analysis of these residual images is presented in Section~\ref{sec:host}.

\subsection{Empirical PSF model construction}\label{sec:psfmodel}

For successful modeling of the quasar and the host galaxy, an accurate model of the instrument PSF is needed. This can be achieved by generating an empirical PSF model from stars in the field of view. 

The JWST/NIRCam PSF varies subtly across the focal plane \citep[e.g.][]{Nardiello22,Zhuang24}, so an empirical PSF assembled from stars at other detector positions is not, in general, the PSF at the quasar position. We therefore build the PSF model in three steps: we assemble a library of stars observed together with the quasars, use \texttt{STPSF} to transfer each star to the quasar position, and stack the corrected stars into the final model.

\subsubsection{PSF star selection and cutout construction} \label{sec:psfstar}

Candidate PSF stars are drawn from the GO~1764 fields of all three quasars. Sources are detected with \texttt{DAOStarFinder} in \texttt{Photutils} and retained if they are brighter than the quasar, unsaturated at the center, away from the detector edges, and free of bright neighbors. Known quasars, duplicate detections, cosmic rays, and hot pixels are rejected, and compact galaxies are removed by visual inspection. The three quasars were observed with the same instrument configuration and placed at nearly the same position on NRCB5, so the stars of the three pointings sample the same focal-plane geometry relative to the quasar and can be pooled into one library. The library contains 31 field stars (7, 7, and 17 in the fields of J0313$-$1806, J1007+2115, and J1342+0928) distributed over both modules. We further select stars from  the supplemental observations described in Section~\ref{sec:supplemental} to increase the size of the PSF library.

For each source and filter, all exposures covering the source are combined with \weave\ onto a common grid aligned with the V3 position angle (V3PA). All images and PSF models are reconstructed with an oversampling factor of 1.5, except for F090W and F115W, for which we adopt a factor of 2 because these filters are the most severely undersampled. 
The positions of the sources are located through the world coordinate system (WCS). For F090W and F115W observations that require higher astrometric precision, they are further refined by iterative centroiding \citep[e.g.][]{Anderson00}. 
Each pixel is weighted by its uncertainty from the ERR array, and pixels flagged in the data quality (DQ) array are excluded. 
The library is then screened filter by filter. We remove stars with insufficient signal-to-noise ratio (S/N), stars whose reconstructions show residual aliasing, stars whose cores show signs of the brighter-fatter effect (BFE), or stars whose PSF mismatch is not reduced by the correction described below.

\subsubsection{PSF mismatch correction}

Direct comparison of the normalized stars shows a field-dependent mismatch concentrated in the first diffraction ring. To remove this dependence, we leverage the wavefront information provided by \texttt{STPSF} to compute the specific model $M_i$ for every source $i$, including the quasar. Each model is evaluated at the source's detector position, uses the wavefront-sensing optical path difference (OPD) closest in time to the observation, and includes the field-dependent telescope and NIRCam wavefront errors. It is weighted by the measured SED of the source and placed on the same grid with the same centering and normalization as the data. In this way, stars from both modules A and B can be candidate PSF stars.

Although \texttt{STPSF} records precise wavefront information, its models are sharper than the reconstructed stars because they omit part of the pixel response, inter-pixel capacitance (IPC), and charge diffusion, as well as any residual blur from the reconstruction. We therefore fit a position-independent convolution kernel $K$ ($11\times11$ output pixels) from the stars themselves:
\begin{equation}
D_i \simeq a_i\,\left(M_i \ast K\right),
\end{equation}
where $D_i$ is the reconstructed star and $a_i$ is a free amplitude. The kernel is fitted jointly to all stars of the three fields in each bandpass by ridge-regularized least squares, with the regularization pulling $K$ toward a $\delta$ function. The fit alternates between $K$ and the amplitudes, and positive outliers outside the core, such as faint neighbors, are clipped between iterations. 

\begin{figure*}[htp!]
    \centering
    \includegraphics[width=1\textwidth, keepaspectratio]{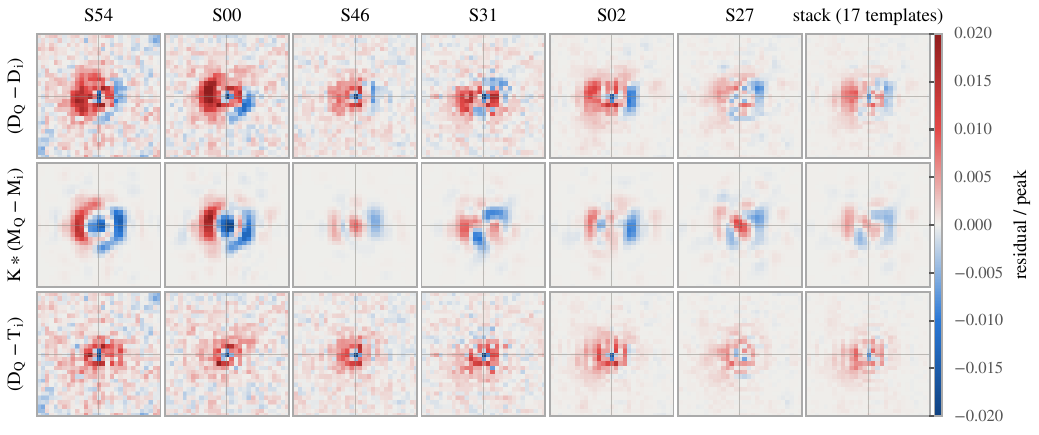} 
    \caption{
    Example of the wavefront correction that transfers the PSF from the field stars to the quasar position, shown for J1342+0928 in F360M within a radius of $0\farcs6$ of the quasar. First row: residuals between the quasar image and each field-star template. Second row: the corresponding model differences, i.e., the \texttt{STPSF} model at the quasar position minus the model at each star's position, convolved with the fitted kernel $K$. Third row: the corrected residuals, given by the first row minus the second, which remove the position-dependent PSF mismatch between each star and the quasar. The last column shows the same quantities for the noise-weighted stack of all templates. The corrected residuals in the third row are consistent across templates, indicating that the remaining structure arises from the quasar image itself rather than from PSF mismatch.
    \label{fig:wafefront_correction}}
\end{figure*}

After obtaining the blur-corrected models at both star positions and quasar positions, stars are then transferred to the quasar position using the model difference smoothed by the fitted kernel:
\begin{equation}
T_i = D_i + K \ast \left(M_Q - M_i\right),
\end{equation}
where $M_Q$ is the model at the quasar position. Figure~\ref{fig:wafefront_correction} visualizes the effect of this correction by comparing direct $D_Q-D_i$ and corrected $D_Q-T_i \equiv (D_Q-D_i) - K \ast (M_Q - M_i)$.
The empirical stars therefore remain the basis of the PSF model, and \texttt{STPSF} supplies only the differential, position-dependent part.

\subsubsection{Final PSF model stacking}

The final PSF model is the noise-weighted mean of the corrected templates, $P_Q=\sum_i w_i T_i/\sum_i w_i$, where $w_i$ is the inverse variance of the background in each stamp. The  procedure is adapted to special cases. For F090W and F115W, the supplemental PSF stars are used to mitigate the larger uncertainties in the STPSF models at these wavelengths. 
For the GO~5221 F200W data of J0313$-$1806, the exposures of each of the four mosaics are reconstructed separately and then shift-stacked with weights proportional to the number of exposures, because the PSF varies at different mosaic positions. For MIRI F560W, we use \texttt{STPSF} MIRI models and scale all analysis radii with $\lambda/D$, because few stars are available in F560W. 

\begin{figure*}[htp!]
    \centering
    \includegraphics[width=1\textwidth, keepaspectratio]{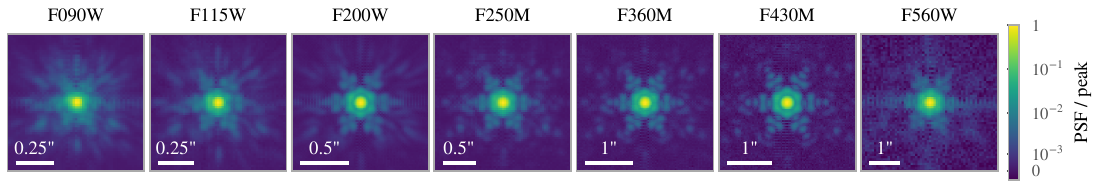} %
    \caption{PSF models for each filter reconstructed using the \weave\ algorithm. To display the diffraction patterns at the same scale, each subplot is zoomed by their FWHMs, and the actual scales are displayed at the lower left corner. Without direct interpolation, \weave\ gives a clear first-zero of the diffraction pattern. \label{fig:J0313psf}}
\end{figure*}

The PSF model-construction workflow is applied to all quasars and filters. The PSF model for J0313$-$1806 is shown in Figure~\ref{fig:J0313psf}, with similar results obtained for the other quasars.

\subsection{Quasar image construction}

We construct the quasar images using the same procedure as for the PSF model, including center determination, dither-parameter fitting, and artifact removal in the combined image. The only difference is that we do not normalize the flux, and instead allow the weight of each quasar cutout to be fine-tuned to minimize the overall noise level.

Although the dither pattern (INTRAMODULEX) is well designed and the field distortion is measured in the previous reduction steps, a redetermination of the quasar center is still required. This is because the observing strategy includes $\sim100$-pixel offsets between exposure groups to fill the gap in the SW detector, which introduces additional uncertainty in the quasar position due to field distortion \citep{Griggio23}.

Appendix~\ref{sec:decomposition} summarizes all the host-galaxy fitting results. The final combined images of all three quasars in all bands are shown in the first row of Figures~\ref{fig:J1007fit}, \ref{fig:J0313fit}, and \ref{fig:J1342fit}.

\section{Host Galaxy Decomposition}\label{sec:host}

In this section, we present our methodology to decompose each quasar image and obtain the host galaxy flux or upper limit.

To streamline the analysis workflow, we developed a Python package, \texttt{Fitting Observed galaXY} (\foxy, in prep.). \foxy\ is a fitting platform with graphics processing unit (GPU) support based on \texttt{torch}, designed to support customizable models and fitting strategies, including gradient-based optimization and Markov chain Monte Carlo (MCMC) sampling. When equipped with point-source and S\'ersic components \citep{Sersic63}, it operates in a manner similar to \texttt{Galight} \citep{Ding21} and \texttt{GALFIT} \citep{Peng02, Peng10}, while retaining the flexibility needed for our reconstruction and PSF-subtraction workflow. In this work, \foxy\ is used to optimize the reconstruction parameters, construct the empirical PSF models, subtract the quasar component, and measure or constrain the host-galaxy fluxes. The specific fitting configurations for each step are described in the following subsections. The source code and documentation for \foxy\ will be made publicly available on GitHub upon publication of this work, together with an archived version corresponding to the analysis presented here.

\subsection{Image fitting strategy}
\label{sec:agn_removal}

For all targets, the quasar and host galaxy profiles are fitted jointly to prevent over-subtraction of the quasar. In each bandpass, the image is modelled as a point source, $A\,I_{\rm PSF}(x-x_0,y-y_0)$, plus a sum of S\'ersic components convolved with the same PSF, and all parameters are fitted simultaneously within a projected radius of 8\,kpc. To align the PSF model with the quasar center while preserving the PSF sharpness, we use the Fourier-based shifting method, the same as \citet{Wolf26}:
\begin{equation}
    I_{\mathrm{PSF}}(x, y)=\mathscr{F}^{-1}\left\{\mathscr{F}\left[I_{\mathrm{PSF}}(x, y)\right] \cdot e^{-2\pi i(u\Delta x+v\Delta y)}\right\},
\end{equation}
where $\mathscr F$ stands for the Fourier transform and $\Delta x$ and $\Delta y$ represent the subpixel shift between the quasar center and the PSF model center. For each target and filter combination, the best-fit subpixel shift, PSF flux, and S\'ersic parameters are first found by least squares, and then sampled by MCMC within the \foxy\ package. All values quoted below are posterior medians with 16th--84th percentile intervals.

\textbf{S\'ersic fitting.} For all morphological fits, we model each extended component with a S\'ersic profile whose index is fixed at $n=1$, because the limited spatial resolution and S/N do not allow the S\'ersic index to be constrained independently, and leaving it free introduces a strong degeneracy with the effective radius and total flux. Although trials with different values of $n$ yielded similar results, fixing it stabilizes the fit but should not be interpreted as evidence for an intrinsically disk-like morphology. We also link the centroid and position angle of each physical component across filters, while allowing its flux, effective radius, and axis ratio to vary independently. We further impose a lower bound of $0.3$\,kpc on the effective radius. This corresponds to approximately half the FWHM of the F360M PSF. This filter has the highest host-to-AGN contrast and avoids the strongest emission lines. A more compact S\'ersic component convolved with the PSF is degenerate with the point source and only absorbs part of its flux.

\textbf{Upper limit finding.} If the host galaxy component is unconstrained in MCMC fit, we discard this component and fit the quasar component only, and use the annulus photometry on the quasar-removed image to estimate the upper limit. We therefore mask the central region of each residual image using a circular aperture with a radius of $1.2\times$ the full width at half maximum (FWHM), approximately corresponding to the first zero radius of the diffraction pattern, measure the residual flux out to 4\,kpc, and estimate the background in the annulus between 4\,kpc and 5\,kpc. The reported $3\sigma$ upper limit is the measured residual flux, if positive, plus three times its uncertainty. Because the residual flux in these filters may contain contributions from PSF mismatch and noise fluctuations, it is treated as a conservative upper limit rather than a detection. The adopted apertures are shown as cyan, green, and orange circles in Figures~\ref{fig:J0313fit}--\ref{fig:J1342fit}. This applies to F090W, F115W, and F560W for J1007+2115, to F090W, F115W, F430M, and F560W for J0313$-$1806, and to F090W for J1342+0928.

The practical sensitivity of the PSF-subtraction analysis reaches host-to-AGN flux ratios of order $1\%$, corresponding to a contrast of approximately five AB magnitudes. The $3\sigma$ limits of the annulus photometry correspond to host-to-AGN ratios of $0.3$--$0.6\%$ in the NIRCam filters, and the faintest modelled host component, J0313$-$1806 in F250M, has a ratio of $0.7\%$.

\subsection{Joint AGN and host-galaxy fitting}

\begin{figure}[!htbp]
    \centering
    \includegraphics[width=\linewidth, keepaspectratio]{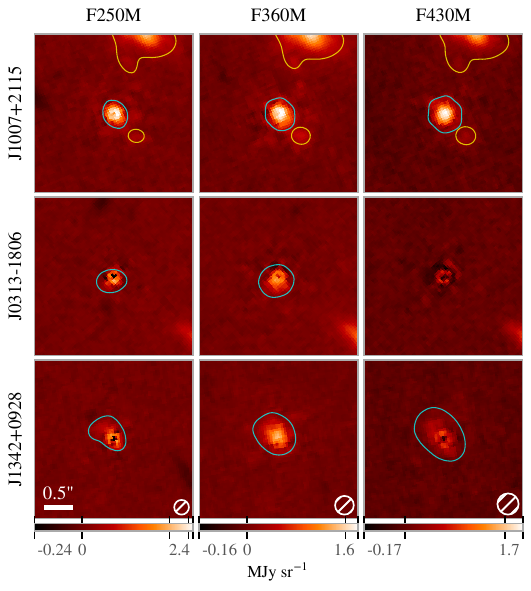} %
    \caption{
    PSF-subtracted residual images of the three quasars in F250M (left), F360M (middle), and F430M (right), shown within a radius of 7\,kpc. Reliably fitted galaxy components are outlined by contours at $3\%$ of their peak flux: yellow contours mark the foreground galaxy in the field of J1007+2115, and cyan contours mark the host-galaxy components of J1342+0928. All images are convolved with a Gaussian kernel of $\sigma=0.6$ output pixels to highlight the overall morphology. The numbers on the colorbar mark the minimum and maximum of the plot, and the ticks mark integer values.
    \label{fig:subtraction}
    }
\end{figure}

Figure~\ref{fig:subtraction} summarizes the PSF-subtracted results from the host-galaxy fitting of these three quasars in three major filters: F250M, F360M, and F430M. Overall, each quasar has a host-galaxy detection in at least three filters. However, there are also non-detections in many filters, e.g. F430M of J0313$-$1806, which are treated as upper limits in the following analysis. For reference, the detailed PSF-subtracted images are listed in the appendix, as the fourth rows in Figures~\ref{fig:J1007fit}, \ref{fig:J0313fit}, and \ref{fig:J1342fit}. The resulting multiwavelength host-galaxy fluxes and upper limits are listed in Table~\ref{tab:flux_table}.

In the field of J1007+2115, we find two nearby foreground sources located to the north and south-west of the quasar, at projected distances of $4.9$--$7.6$\,kpc and $2.8$\,kpc (see Figure~\ref{fig:J1007fit}). These two sources are unlikely to be physically associated companions, as they do not exhibit a Lyman-alpha break in F090W, indicating that they are at a lower redshift. They are subtracted from the images and are not counted toward the host. Within a projected distance of 2\,kpc from the quasar center, the residual images show a weak and compact flux excess centered on the quasar and slightly elongated along the south-west direction. The excess does not show in F090W, consistent with emission at the quasar redshift. This feature has a low S/N in the individual images but appears consistently in F250M, F360M, and F430M filters, where the joint fit recovers a host component with fluxes of $1.76^{+0.15}_{-0.15}$, $1.68^{+0.19}_{-0.19}$, and $1.95^{+0.24}_{-0.21}\,\mu\mathrm{Jy}$ ($m_{\rm AB}=23.29\pm0.09$, $23.33\pm0.12$, and $23.18\pm0.12$\,mag), corresponding to host-to-AGN flux ratios of $5.7\pm0.5\%$, $4.6\pm0.5\%$, and $5.2\pm0.6\%$. Its effective radius converges to the adopted lower bound ($R_{\rm e}=0.30$--$0.32$\,kpc) in all three filters, so the host is unresolved and its flux should be regarded as that of a compact, centrally concentrated excess rather than of an extended disk. In F115W and F560W the host component is unconstrained, and the annulus photometry gives $3\sigma$ upper limits of $0.06$ and $0.25\,\mu\mathrm{Jy}$ ($<0.32\%$ and $<0.56\%$ of the AGN flux).

For J0313$-$1806, we do not detect any foreground object, and we find a similar residual excess (see Figure~\ref{fig:J0313fit}). This excess is seen in F200W, F250M, and F360M toward the south-east of the quasar, offset by $0.43^{+0.11}_{-0.09}$\,kpc. The consistent appearance of this feature across multiple filters suggests that it is related to the host galaxy with fluxes of $0.63^{+0.03}_{-0.03}$, $0.21^{+0.05}_{-0.06}$, and $0.45^{+0.12}_{-0.10}\,\mu\mathrm{Jy}$ ($m_{\rm AB}=24.41\pm0.06$, $25.59\pm0.29$, and $24.78\pm0.27$\,mag) in F200W, F250M, and F360M, corresponding to host-to-AGN flux ratios of $2.7\pm0.1\%$, $0.7\pm0.2\%$, and $1.4\pm0.4\%$. The component is compact, with $R_{\rm e}=0.33^{+0.01}_{-0.01}$, $0.35^{+0.11}_{-0.04}$, and $0.38^{+0.07}_{-0.05}$\,kpc, close to the adopted lower bound. No host component is recovered in F115W, F430M, and F560W, where the annulus photometry gives $3\sigma$ upper limits of $0.05$, $0.16$, and $0.20\,\mu\mathrm{Jy}$ ($<0.49\%$, $<0.44\%$, and $<0.50\%$ of the AGN flux). 
In particular, although the residual in the F200W image shows strong fluctuations, we attribute it to imperfect PSF subtraction caused by the dither pattern used in program GO 5221, which is not optimized to preserve PSF stability across exposures. The per-pixel uncertainties of the F200W fit are accordingly inflated by a factor of $2.5$ to reach a reduced $\chi^2$ of unity. 

For J1342+0928, we obtain the strongest and most robust detection of the host galaxy (see Figure~\ref{fig:J1342fit}). In F360M, there is a clear extended structure on the north side of the quasar, along with a clumpy feature about $1.4$\,kpc to the north-east. Since the F360M bandpass does not include strong emission lines, this detection traces the stellar continuum of the host galaxy. Similar extended structures are also seen in the F115W, F250M, and F430M images, further supporting that this is a real host galaxy detection rather than a residual. The high S/N and clear morphology in this case enable reliable multi-component structural modeling: we fit one central excess and one secondary component representing the north-eastern extended emission, jointly with the point source, in F115W, F250M, F360M, F430M, and F560W. The centroid of the primary component is offset from the quasar by a projected distance of $0.32^{+0.02}_{-0.01}$\,kpc, and the extended component lies at $1.41^{+0.18}_{-0.13}$\,kpc. The best-fitting effective radius and axis ratio of the primary component are $R_{\rm e}=0.47^{+0.08}_{-0.07}$\,kpc and $q=0.73^{+0.12}_{-0.08}$ in F360M, $R_{\rm e}=0.81^{+0.10}_{-0.11}$\,kpc and $q=0.51^{+0.11}_{-0.10}$ in F430M, and $R_{\rm e}=1.11^{+0.09}_{-0.07}$\,kpc and $q=0.79^{+0.09}_{-0.08}$ in F115W, with the major axis pointing toward the extended component. The extended component has asymmetric and clumpy morphology, so we primarily use this component to estimate the total flux. Other parameters provide a model-dependent description rather than evidence for a single well-resolved disk.

In Figure~\ref{fig:subtraction}, the two components (central excess plus extended) of J1342+0928 are shown within a single contour. The total host model has fluxes of $1.03^{+0.07}_{-0.07}$ and $0.68^{+0.07}_{-0.07}\,\mu\mathrm{Jy}$ in F360M and F430M, respectively, where the clump contributes $0.16^{+0.05}_{-0.05}$ and $0.11^{+0.03}_{-0.03}\,\mu\mathrm{Jy}$. These correspond to $m_{\rm AB}=23.86\pm0.08$ and $24.32\pm0.11$\,mag and to host-to-AGN flux ratios of $4.2\pm0.3\%$ and $2.6\pm0.3\%$. The host is also detected in F115W and F250M, with $0.27^{+0.02}_{-0.02}$ and $0.56^{+0.06}_{-0.06}\,\mu\mathrm{Jy}$ ($1.4\pm0.1\%$ and $2.3\pm0.3\%$ of the AGN flux), while the F560W measurement of $0.57^{+0.23}_{-0.18}\,\mu\mathrm{Jy}$ ($2.1\pm0.7\%$) is only marginally significant. Measurements in the remaining filters are listed in Table~\ref{tab:flux_table}. The model and residual images are shown in Figure~\ref{fig:J1342fit}.

\begin{deluxetable*}{llccccc}
\tablecaption{Measured AGN and host-galaxy fluxes of the $z\sim7.5$ quasar samples \label{tab:flux_table}}
\tablehead{
\colhead{\shortstack{Quasar\\(1)}} &
\colhead{\shortstack{Filter\\(2)}} &
\colhead{\shortstack{AGN Flux ($\mu$Jy)\\(3)}} &
\colhead{\shortstack{AGN Mag\\(4)}} &
\colhead{\shortstack{Host Flux ($\mu$Jy)\\(5)}} &
\colhead{\shortstack{Host Mag\\(6)}} &
\colhead{\shortstack{Host Ratio\\(7)}}
}
\startdata
J1007+2115 & F090W & 0.04 & 27.30 & $<0.09$ & $>26.52$ & $-$ \\
           & F115W & 20.18 & 20.64 & $<0.06$ & $>26.87$ & $<0.32\%$ \\
           & F250M & 30.99 & 20.17 & $1.76^{+0.15}_{-0.15}$ & $23.29\pm0.09$ & $5.67\pm0.48\%$ \\
           & F360M & 36.82 & 19.98 & $1.68^{+0.19}_{-0.19}$ & $23.33\pm0.12$ & $4.57\pm0.51\%$ \\
           & F430M & 37.68 & 19.96 & $1.95^{+0.24}_{-0.21}$ & $23.18\pm0.12$ & $5.17\pm0.59\%$ \\
           & F560W & 43.84 & 19.80 & $<0.25$ & $>25.42$ & $<0.56\%$ \\
\hline
J0313$-$1806 & F090W & $-$ & $-$ & $-$ & $-$ & $-$ \\
           & F115W & 10.38 & 21.36 & $<0.05$ & $>27.14$ & $<0.49\%$ \\
           & F200W & 23.29 & 20.48 & $0.63^{+0.03}_{-0.03}$ & $24.41\pm0.06$ & $2.70\pm0.14\%$ \\
           & F250M & 28.78 & 20.25 & $0.21^{+0.05}_{-0.06}$ & $25.59\pm0.29$ & $0.73\pm0.19\%$ \\
           & F360M & 30.93 & 20.17 & $0.45^{+0.12}_{-0.10}$ & $24.78\pm0.27$ & $1.44\pm0.36\%$ \\
           & F430M & 36.60 & 19.99 & $<0.16$ & $>25.87$ & $<0.44\%$ \\
           & F560W & 39.94 & 19.90 & $<0.20$ & $>25.64$ & $<0.50\%$ \\
\hline
J1342+0928 & F090W & $-$ & $-$ & $-$ & $-$ & $-$ \\
           & F115W & 19.37 & 20.68 & $0.27^{+0.02}_{-0.02}$ & $25.33\pm0.08$ & $1.39\pm0.10\%$ \\
           & F250M & 23.99 & 20.45 & $0.56^{+0.06}_{-0.06}$ & $24.52\pm0.12$ & $2.35\pm0.26\%$ \\
           & F360M & 24.56 & 20.42 & $1.03^{+0.07}_{-0.07}$ & $23.86\pm0.08$ & $4.21\pm0.30\%$ \\
           & F430M & 25.69 & 20.38 & $0.68^{+0.07}_{-0.07}$ & $24.32\pm0.11$ & $2.64\pm0.27\%$ \\
           & F560W & 27.58 & 20.30 & $0.57^{+0.23}_{-0.18}$ & $24.51\pm0.39$ & $2.07\pm0.74\%$ \\
\enddata
\tablecomments{
Measured AGN and host-galaxy fluxes for the three $z\sim7.5$ quasars in different JWST filters. Fluxes are reported in units of $\mu$Jy, and magnitudes are given in the AB system. Column (3) gives the point-source flux of the joint fit. For the filters in which the host galaxy is modelled with S\'ersic components, Column (5) lists the total model flux of the host components (posterior median with 16th--84th percentile uncertainties); for the remaining filters, it lists the $3\sigma$ upper limit from the annulus photometry of the quasar-removed image, and Column (6) gives the corresponding lower limit on the magnitude. Column (7) gives the ratio between the host-galaxy and AGN fluxes. Entries marked with ``--'' indicate that the AGN is not significantly detected in F090W, so that the host ratio is undefined.
}
\end{deluxetable*}

\subsection{Stellar-mass measurement}\label{sec:mstar}

Given the limited number of host-galaxy photometric constraints, we do not attempt to perform a full stellar-population fit with free age, metallicity, dust attenuation, and star-formation history. The host galaxies are detected in only three to five filters per object at rest-frame wavelengths of $0.13$--$0.66\,\mu\mathrm{m}$, and two of these filters contain strong nebular lines (H$\beta$+[\ion{O}{3}] in F430M and H$\alpha$ in F560W). Such a fit would be highly degenerate and would yield formal uncertainties that are dominated by the adopted priors rather than by the data. Instead, we adopt the host-galaxy SED model   of \citet{Marshall25} as an empirical template for a JWST-resolved high-redshift quasar host galaxy.

\citet{Marshall25} measured a host-galaxy stellar mass of 
$M_\star=(3.0^{+2.5}_{-1.4})\times10^9\,M_\odot$
for quasar J1120+0641 at $z=7.08$, together with a black-hole mass of 
$M_\mathrm{BH}=(1.9^{+2.9}_{-1.1})\times10^9\,M_\odot$. 
Their host SED was derived with \texttt{Prospector} \citep{Johnson21} from the NIRCam F115W, F200W, and F356W photometry of the host, together with its H$\beta$ and [O~{\sc iii}]~$\lambda\lambda4959,5007$ line fluxes from NIRSpec IFU spectroscopy. The model assumes a \citet{Chabrier03} initial mass function and a \citet{Calzetti00} dust attenuation model. Its preferred star-formation history is a delayed-$\tau$ model plus a recent starburst, which formed $\sim60\%$ of the stellar mass, with a sub-solar stellar metallicity of $\log(Z/Z_\odot)\simeq-0.5$. The template therefore includes nebular emission lines, which is important for our F430M and F560W fluxes. Its continuum is constrained by photometry only up to rest-frame $\sim0.44\,\mu\mathrm{m}$ and by the line fluxes near $0.5\,\mu\mathrm{m}$, so its shape at longer wavelengths relies on the stellar-population model.
J1120+0641 is, to date, the quasar host galaxy with the most secure JWST detection at the redshift close to our targets, and, like our targets, it is a luminous quasar at the end of the reionization epoch. Its host-galaxy SED therefore provides the most appropriate empirical reference available. Using the observed SED of a comparable object, rather than a synthetic stellar population, also reduces the problem to a single free parameter, the flux normalization, which is all that our photometry can constrain.

For each quasar, we shift the template to the corresponding redshift and scale its normalization to match the measured host-galaxy fluxes:
$$
\begin{aligned}
M_{\star,\mathrm{target}}
=&
M_{\star,\mathrm{template}}
\times
\left(
\frac{D_L(z_\mathrm{target})}{D_L(z_\mathrm{template})}
\right)^2
\\&
\times
\frac{F_{\mathrm{target}}}{F_{\mathrm{template}}}
\times
\frac{1+z_\mathrm{template}}{1+z_\mathrm{target}}
.
\end{aligned}
$$

\begin{figure*}[htp!]
    \centering
    \includegraphics[width=\textwidth]{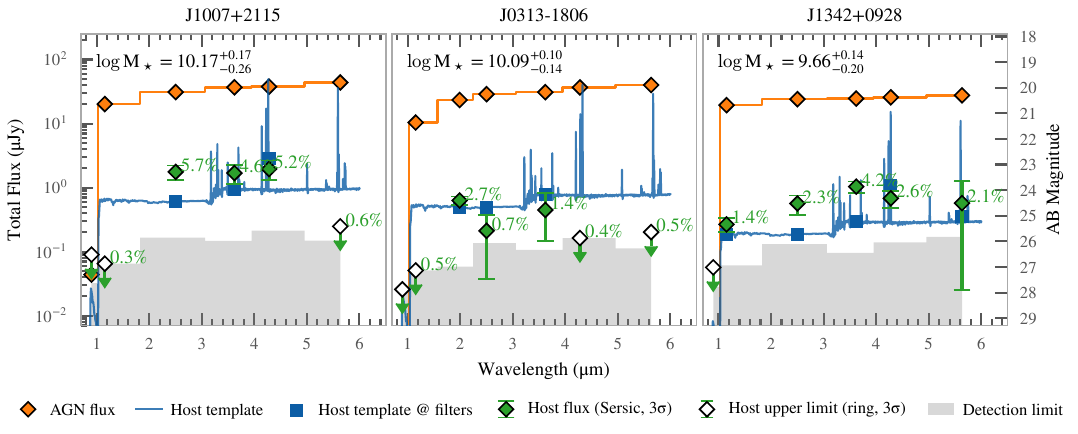} 
    \caption{
    Spectral energy distributions of the AGN and host-galaxy components of the three quasars. The yellow line shows the AGN component. The green points show the host fluxes from the S\'ersic fits with their uncertainties, labelled with the corresponding host-to-AGN flux ratios, and the downward arrows show the $3\sigma$ upper limits from annular photometry in the remaining filters. The blue curve shows the host-galaxy SED of J1120+0641 from \citet{Marshall25}, redshifted and scaled jointly to the S\'ersic-fit fluxes. The blue points and shaded region give its synthetic filter fluxes and uncertainty. The gray shaded regions indicate the 16--84 percentile detection limits derived from the error maps. The stellar mass labelled in each panel is the posterior median of the template normalization. Its uncertainty is statistical only, with the flux errors inflated by $\sqrt{\chi^2_\nu}$, and excludes the systematic uncertainty of the template (Section~\ref{sec:mstar}). The jumps between adjacent filters are dominated by filter-to-filter PSF-mismatch and brighter-fatter errors (Section~\ref{sec:psfsys}) and should not be interpreted as intrinsic SED features.
    \label{fig:sed}
    }
\end{figure*}

Under the assumption that the stellar mass-to-light ratio remains fixed within the adopted template, the inferred stellar mass scales linearly with the flux normalization. The normalization $F_{\mathrm{target}}/F_{\mathrm{template}}$ is fitted to the host-galaxy fluxes using the filters that have reliable S\'ersic fits (Table~\ref{tab:flux_table}). The posterior of the normalization is sampled with a flat prior, and we report its median and 16th--84th percentiles. Because the template does not reproduce the measured colors in detail, the uncertainties of the host fluxes are inflated by the square root of the reduced $\chi^2$ of the scaling fit ($\chi^2_\nu\simeq26$--$48$), so that the quoted errors include the mismatch between the template shape and the data. The systematic uncertainty associated with the choice of template, including the uncertainty of the template mass itself ($\sim0.27$\,dex), is not included in the formal fitting uncertainty. The scaled templates are compared with the measured host fluxes in Figure~\ref{fig:sed}.

Since the host galaxies of all three quasars are detected in at least three filters, we treat all the resulting stellar masses as reliable measurements within the assumptions of the adopted SED template. For J1342+0928, the scaled template yields
$\log(M_\star/M_\odot)=9.66^{+0.14}_{-0.20}$
from the five filters F115W, F250M, F360M, F430M, and F560W. 
For J1007+2115, the three-filter fits (F250M, F360M, and F430M) give
$\log(M_\star/M_\odot)=10.17^{+0.17}_{-0.26}$, 
and for J0313$-$1806, the three-filter fits (F200W, F250M, and F360M) give
$\log(M_\star/M_\odot)=10.09^{+0.10}_{-0.14}$,
respectively. 

\begin{figure*}[htp!]
    \centering
    \includegraphics[width=1\textwidth, keepaspectratio]{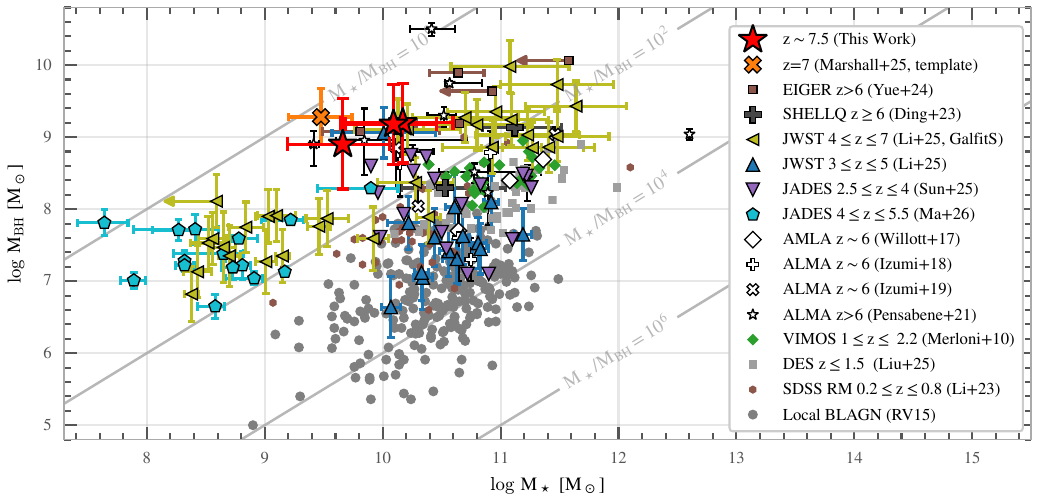} 
    \caption{High-redshift quasars placed in the context of the local $M_\mathrm{BH}$--$M_\star$ relationship. The three $z\sim7.5$ quasars from this work are shown as red stars. The error bars of the black-hole masses include both the measurement uncertainties and the intrinsic scatter of the H$\beta$-based virial calibrations, as described in Table~\ref{tab:info}. The error bars of the stellar masses are the sum of the statistical uncertainties (the 16th--84th percentiles of the template-scaled stellar masses) and the systematic uncertainty of $^{+0.26}_{-0.27}$\,dex from the template mass of J1120+0641 \citep{Marshall25}. Lines of constant $M_\mathrm{BH}/M_\star$ ratio are shown for reference.
    JWST quasar and AGN host-galaxy measurements from \citet{Yue24,Marshall25,Silverman25,Li25,Sun25, Ma26} and the calibration of $4\lesssim z\lesssim7$ quasars decomposed with GalfitS by \citet{Li25GalfitS} are shown as colored markers with black borders; the single stellar-mass upper limit in the latter sample is marked by an arrow, and the quasars that this sample has in common with \citet{Yue24,Silverman25,Marshall25} appear with both measurements. In particular, the template SED from \citet{Marshall25} is marked as an orange cross. We also include high-redshift quasars detected with ALMA from \citet{Willott17,Izumi18,Izumi19,Pensabene21}, shown as white markers with black borders. Low-redshift and local measurements from \citet{Merloni10,RV15,Li23,Liu25} are displayed as colored markers without borders.
    \label{fig:mbhms}}

\end{figure*}

Combined with the black-hole masses in Table~\ref{tab:info}, these stellar masses correspond to $M_\mathrm{BH}/M_\star\simeq0.13$--$0.22$ and place all three quasars well above the local $M_\mathrm{BH}$--$M_\star$ relation, consistent with previous JWST studies of high-redshift quasars. We use these values, together with their uncertainties, in the subsequent discussion of the $M_\mathrm{BH}$--$M_\star$ relation (Figure~\ref{fig:mbhms}).


\section{Discussion}\label{sec:discussion}

\subsection{Implications for SMBH--Host Galaxy Evolution at \texorpdfstring{$z\sim7.5$}{z ~ 7.5}}

For all three quasars, we adopt single-epoch virial black-hole mass estimates based on the broad H$\beta$ emission line and the 5100\,\AA\ continuum luminosity measured from JWST/NIRSpec IFU spectroscopy \citep{Liu24,Wolf26,Trefoloni25}, as listed in Table~\ref{tab:info}. These masses are estimated using the calibration of \citet{VP06} for J1007+2115 and J1342+0928 and that of \citet{Shen24} for J0313$-$1806. They are broadly consistent with the previous Mg~{\sc ii}-based estimates \citep{Banados18,Yang20,Wang21} within the intrinsic scatter of the virial calibrations ($\sim0.5$\,dex).

For J1007+2115, \citet{Liu24} reported two H$\beta$-based black-hole mass estimates of $(7.0\pm0.4)\times10^8\,M_\odot$ and $(2.5\pm0.2)\times10^9\,M_\odot$, depending on whether the narrowest Gaussian component of the H$\beta$ line profile (FWHM $\simeq1240\,\mathrm{km\,s^{-1}}$) is included in the broad-line emission. Given the possibility of unresolved non-broad-line region (non-BLR) emission in this component, we adopt the higher mass estimate obtained by excluding this component, which corresponds to an Eddington ratio of $\lambda_\mathrm{Edd}=0.6\pm0.1$, compared to $2.2\pm0.1$ for the lower mass estimate. Even if the lower mass estimate is adopted, J1007+2115 remains well above the local $M_\mathrm{BH}$--$M_\star$ relation.

Figure~\ref{fig:mbhms} places our three quasars in the context of measurements of the $M_{\mathrm{BH}}$--$M_\star$ relation from the local Universe to $z>7$. All three objects occupy the upper-left region of the diagram, although the numerical ratios remain subject to the stellar-population assumptions discussed in Section~\ref{sec:mstar}. At their inferred stellar masses, the black holes lie $\sim2.7$--$3.0$\,dex above the local broad-line AGN relation of \citet{RV15}. Such large offsets are unlikely to be explained solely by uncertainties in the virial black-hole mass estimates. We therefore consider it more likely that the stellar masses are genuinely low or that the starlight is attenuated by dust (Section~\ref{sec:alma}).

The comparison samples in Figure~\ref{fig:mbhms} span a wide range of redshifts and selection methods. At low redshift, the broad-line AGNs selected by \citet{RV15} define the reference distribution based on their total host-galaxy stellar masses. At intermediate redshifts, the reverberation-mapped SDSS quasars at $0.2\lesssim z\lesssim0.8$ \citep{Li23}, variability-selected DES AGNs at $z\lesssim1.5$ \citep{Liu25}, and type-1 AGNs from zCOSMOS at $1<z<2.2$ \citep{Merloni10} extend toward higher $M_{\mathrm{BH}}/M_\star$ ratios but largely occupy the region between the local sample and the luminous high-redshift quasars. At $z\sim1$--4, the broad-line AGNs selected from JWST near-infrared spectroscopy by \citet{Sun25} lie predominantly in massive hosts and remain broadly consistent with the low-redshift relation, while the galaxy-selected sample of 13 moderate-luminosity AGNs at $z\sim3$--5 from \citet{Li25} similarly reveals a population with relatively low $M_{\mathrm{BH}}/M_\star$.  At $z\gtrsim6$, the quasar samples display a much broader distribution: the luminous quasars from Emission-line galaxies and Intergalactic Gas in the Epoch of Reionization (EIGER) \citep{Yue24} and J1120+0641 \citep{Marshall25} occupy the high-$M_{\mathrm{BH}}/M_\star$ region, with J1120+0641 reaching a ratio of order $0.5$, whereas the lower-luminosity quasars from the Subaru High-z Exploration of Low-Luminosity Quasars (SHELLQs) extend closer to the low-redshift relation \citep{Ding23,Ding25,Silverman25}. Finally, the optically selected $z\sim6$ quasars with ALMA [C~{\sc ii}] detections \citep{Willott17,Izumi18,Izumi19,Pensabene21} generally occupy higher inferred host-mass and lower $M_{\mathrm{BH}}/M_{\rm host}$ regions than the luminous JWST quasars, although their [C~{\sc ii}]-based dynamical masses are not directly equivalent to the stellar masses used for the other samples. Overall, Figure~\ref{fig:mbhms} shows that the most luminous quasar-selected samples preferentially populate the upper envelope of $M_{\mathrm{BH}}/M_\star$, whereas lower-luminosity and galaxy-selected samples extend substantially closer to the local relation.

Taken together, the comparison samples show that extremely luminous quasar-selected objects at high redshift preferentially occupy the high-$M_{\mathrm{BH}}/M_\star$ envelope, whereas lower-luminosity or galaxy-selected AGNs extend closer to the local relation. 
This difference is partly expected from the Lauer bias \citep{Lauer07}: because the galaxy stellar-mass function declines steeply at high masses and the intrinsic $M_{\mathrm{BH}}$--$M_\star$ relation has nonzero scatter, a luminosity-selected sample preferentially includes moderately massive galaxies whose black holes scatter above the mean relation. This effect is especially relevant to our three quasars, which were selected from wide-field surveys for their exceptional ultraviolet (UV) luminosities, $-26.76\lesssim M_{1450}\lesssim-26.13$, and contain black holes with $\log(M_{\mathrm{BH}}/M_\odot)\simeq9.0$--$9.4$. They therefore represent the luminous, high black hole mass tail of the $z>7$ population, for which the selection bias is expected to be strongest. Although this bias does not alter the measured positions of the individual objects in Figure~\ref{fig:mbhms}, it may account for part of their displacement from the local relation. Consequently, this sample demonstrates the existence of extreme high-$M_{\mathrm{BH}}/M_\star$ systems at $z\sim7.5$, but cannot by itself determine the normalization or intrinsic scatter of the underlying relation without forward modeling the quasar selection function, Eddington-ratio distribution, and mass-measurement uncertainties. 

However, the population-level selection bias would not change the measured properties for these three individual sources. The robust conclusion is therefore that extremely luminous quasars at $z\sim7.5$ can reside in galaxies with relatively modest assembled stellar mass. Whether these systems represent a temporary phase in which black-hole growth precedes stellar-mass assembly, or instead constitute the selection-favored upper tail of a broad and possibly non-evolving intrinsic relation, cannot yet be distinguished. A larger sample spanning a wider range of quasar luminosities and selected with a well-characterized selection function will be required to determine which interpretation dominates.

\subsection{Consistency with ALMA [C~{\sc ii}] Constraints}\label{sec:alma}

All three quasar hosts have been detected in [C~{\sc ii}] and dust continuum emission with ALMA or the Northern Extended Millimeter Array (NOEMA). For J1007+2115, the far-infrared continuum implies a star-formation rate of $\sim1000\,M_\odot\,{\rm yr^{-1}}$ and a dust mass of $3.2\times10^8\,M_\odot$ \citep{Yang20, Wang24}, and carbon monoxide (CO) observations give a gas-to-dust ratio of $\sim130$ \citep{Feruglio23}. For J0313$-$1806, the corresponding values are $\sim270\,M_\odot\,{\rm yr^{-1}}$ and $7.8\times10^7\,M_\odot$ \citep{Wang21, Wang24}. For J1342+0928, they are $\sim150\,M_\odot\,{\rm yr^{-1}}$ and $\sim(0.4$--$4)\times10^8\,M_\odot$ \citep{Venemans17, Novak19}. For a gas-to-dust ratio of $\sim100$, these dust masses correspond to gas masses of $\sim10^{9.5}$--$10^{10.5}\,M_\odot$. In contrast, our JWST measurements constrain the assembled stellar component directly through rest-frame optical continuum emission.

For J1007+2115 and J0313$-$1806, we measure stellar masses of $\log(M_\star/M_\odot)=10.17^{+0.17}_{-0.26}$ and $10.09^{+0.10}_{-0.14}$, comparable to the gas masses implied by their dust continuum. However, the two hosts differ in their dust content. J0313$-$1806 has a dust mass below the median of luminous $z>6.5$ quasar hosts \citep{Wang24}, so strong obscuration of its stellar light is less likely; its stellar mass is instead limited by the F200W measurement from GO~5221, whose dither pattern does not preserve PSF stability across exposures (Section~\ref{sec:agn_removal}). J1007+2115, in contrast, has one of the largest dust masses in that sample, and attenuation stronger than that of the J1120+0641 template cannot be excluded; such attenuation would raise rather than lower its stellar mass. Its host is undetected in F115W but clearly detected at longer wavelengths, which would suggest a heavily reddened rest-frame UV continuum. However, the hosts of J1007+2115 and J0313$-$1806 are compact, with effective radii of only a few hundred parsecs in several filters, so their measured fluxes are dominated by the region where PSF mismatch and the BFE are largest. Because these systematics vary with wavelength, the flux ratios between filters, and hence the inferred continuum slopes, are not reliable for these two sources; we discuss these limitations in Section~\ref{sec:psfsys}.

J1342+0928 provides the most direct comparison because it has extended components not directly contaminated by quasar flux. High-resolution ALMA imaging shows chaotic [C~{\sc ii}] kinematics reminiscent of an ongoing merger rather than a coherent rotating disk \citep{Banados19}. A thin-disk model of these data yields $M_{\rm dyn}\approx2.4\times10^9\,M_\odot$, comparable to the black-hole mass and below our stellar mass of $\log(M_\star/M_\odot)=9.66^{+0.14}_{-0.20}$. However, the fitted velocity dispersion exceeds the rotation velocity by more than a factor of two, and \citet{Banados19} caution that the disk assumption may not hold. Our stellar mass therefore supports their conclusion that thin-disk dynamical masses are unreliable for this system.

In summary, the ALMA observations show that all three hosts are rich in cold gas and dust and are forming stars at rates of $\sim10^2$--$10^3\,M_\odot\,{\rm yr^{-1}}$, while the JWST measurements indicate stellar masses of only $\sim10^{9.7}$--$10^{10.2}\,M_\odot$, comparable to their gas masses. With $M_{\rm BH}/M_\star\simeq0.13$--$0.22$, the black holes are already far more massive relative to their hosts than in the local Universe. These results support a picture in which rapid SMBH growth occurs in galaxies that are still in the process of building their stellar mass \citep{Vestergaard04}.

\subsection{Consistency with current IFU results} \label{sec:ifu}

All three quasars in our sample have existing JWST/NIRSpec IFU observations, which allow us to test whether the extended emission in our PSF-subtracted images is spatially associated with known emission-line structures.

For J1007+2115, \citet{Liu24} analyzed the GO~1764 IFU data and reported a highly blueshifted, broad [O~{\sc iii}] outflow extending $\sim2$\,kpc toward the south-west of the quasar. The [O~{\sc iii}] line falls in F430M, but the host component we detect is compact, with an effective radius of only $\sim0.3$\,kpc, and its F430M flux is not enhanced relative to F250M and F360M. Because the inter-filter flux ratios of this compact host are not reliable (Section~\ref{sec:psfsys}), we cannot isolate an outflow contribution, and we do not claim an imaging counterpart of this feature.

For J0313$-$1806, \citet{Wolf26} found that the quasar is [O~{\sc iii}]-weak and detected a kpc-scale, offset H$\beta$-emitting shell without significant [O~{\sc iii}] emission, which they interpret as the fossil remnant of a recent blowout. Consistent with this, the host is detected in F200W, F250M, and F360M but not in F430M, which contains both H$\beta$ and [O~{\sc iii}]. The shell lies close to the quasar, where PSF mismatch dominates our residuals, so we cannot establish a one-to-one correspondence with the IFU structure.

For J1342+0928, \citet{Trefoloni25} used IFU data from the Galaxy Assembly with NIRSpec Integral Field Spectroscopy (GA-NIFS) survey to report extended [O~{\sc iii}] emission on $\sim7$\,kpc scales, a nuclear ionized outflow on $\lesssim0.6$\,kpc scales, and several [O~{\sc iii}] clumps, including one $\sim0\farcs7$ to the north-east that is connected to the quasar by an ionized bridge of low velocity dispersion. When their [O~{\sc iii}] map is overlaid on our F360M residual, the compact north-eastern component of our decomposition coincides with the excess [O~{\sc iii}] emission near the nucleus. F360M contains no strong emission line, so this coincidence is not caused by line contamination. Instead, it indicates that continuum and ionized gas emission arise from the same structure, which argues against the component being a pure PSF-subtraction artifact. 


\subsection{Extended Continuum Structure in J1342+0928}

J1342+0928 at $z=7.54$ was the first quasar discovered beyond $z=7.5$ \citep{Banados18}. It has a bolometric luminosity of $L_\mathrm{bol}\simeq4\times10^{13}\,L_\odot$, and its spectrum shows a Gunn--Peterson damping wing, suggesting that it lies in a significantly neutral intergalactic medium.

Among the three quasars, J1342+0928 shows the clearest extended continuum emission after PSF subtraction. The host is detected in all five filters from F115W to F560W, with host-to-AGN flux ratios of $1.4$--$4.3\%$ that peak in F360M. Because F360M traces the rest-frame optical continuum and contains no strong emission line, this emission most likely arises from stars. The decomposition requires a primary extended component, offset by $\sim0.3$\,kpc from the quasar and with $R_{\rm e}\approx0.4$--$1.1$\,kpc depending on the filter, together with a compact clump at a projected distance of $\sim1.4$\,kpc toward north-east.

The stellar emission is considerably more compact than the cold interstellar medium. \citet{Banados19} resolved the [C~{\sc ii}] and dust continuum emission into structures of $\sim3.2\times6.4$\,kpc and $\sim2.3\times4.0$\,kpc, respectively, whereas the starlight we detect is confined to the central $\sim1.5$\,kpc. The compact stellar component is close to the effective radius of $\sim0.35$\,kpc predicted for the host of the brightest Blue Tides quasar at the same redshift \citep{Tenneti19}, which \citet{Banados19} found to be at odds with the extended [C~{\sc ii}] emission. Together, these observations suggest that the stars are concentrated near the nucleus while the gas extends over several kpc. \citet{Banados19} also found that the [C~{\sc ii}] emission breaks up into two separate peaks. The clump in our images may correspond to one of these substructures, but the $\sim1$\,kpc ALMA beam prevents a one-to-one association.

This irregular morphology resembles the disturbed continuum structures reported in other JWST studies of high-redshift quasar hosts, including the merging host of J1120+0641 \citep{Yue24, Marshall25}, and supports a picture in which rapid black-hole growth at $z>7$ occurs in a still-assembling galaxy. With the current data, however, we cannot determine whether the clump is a star-forming region, a tidal feature, or a close companion, although its association with nuclear [O~{\sc iii}] emission (Section~\ref{sec:ifu}) suggests that it contains ionized gas. Moreover, the compact primary component overlaps with the first diffraction ring of the PSF, where PSF mismatch dominates the systematic uncertainty (Section~\ref{sec:psfsys}). 

\subsection{Empirical PSF Systematics and the PSF-subtraction Floor}
\label{sec:psfsys}

We first quantify how much the reconstruction itself contributes to the residual floor. In the idealized simulations of Appendix~\ref{app:comparison}, \weave\ reconstructs a point source to within $\lesssim0.1\%$ of its total flux, compared to deviations of up to $\sim2\%$ for \drizzle. To test whether this advantage also applies to real data, we reconstruct J0313$-$1806 and its PSF with both methods, smooth the \weave\ products to the noise level of \drizzle, and fit each quasar image with a point source alone (Figure~\ref{fig:compare_driz_weave}). We then compare the residual root mean square (rms), normalized by the PSF peak, within the core ($r<1.2\,\mathrm{FWHM}$). A large improvement is achieved. In F430M, where no host is detected, \weave\ lowers the core residual by a factor of 5.5 and the peak residual from $4.3\%$ to $0.7\%$ of the PSF peak. In F250M and F360M, after subtracting the same host model from both reconstructions, the core residual decreases by a factor of 1.7 in each bandpass. Summed over the core, the mismatch floor expressed as a fraction of the AGN flux decreases from $4.0\%$ to $2.4\%$, from $2.5\%$ to $1.2\%$, and from $4.8\%$ to $0.9\%$ in F250M, F360M, and F430M filters, respectively. Because the hosts we detect are compact, with most of their light inside the core, this directly lowers their detection threshold. 

The remaining floor is set by the mismatch between the reconstructed empirical PSF and the true PSF at the quasar position. The dedicated PSF stars of GO~1764 lack the S/N needed for an empirical model, and the field stars sample detector positions different from that of the quasar. NIRCam PSFs vary by up to $\sim15$--$20\%$ across the detector and by $\sim3$--$4\%$ between epochs \citep{Nardiello22,Zhuang24}. In our data this variation appears mainly as a field-dependent asymmetry of the first diffraction ring. The \texttt{STPSF}-based transfer (Section~\ref{sec:psfmodel}) removes most of this spatial and temporal dependence and makes the field stars usable. In F090W and F115W, however, the transfer is less accurate, so we instead average the mismatch over a large number of archival stars; the F115W host of J1342+0928 obtained in this way is consistent with the other filters. Because the diffraction pattern scales with wavelength, the first ring overlaps most strongly with the scales of host emission in the long-wavelength filters, where a small mismatch in ring amplitude or radius can mimic or hide a compact host.

Detector-level non-linearities are a further source of mismatch. IPC and the BFE couple neighboring pixels and make the effective PSF depend on the illumination level \citep[e.g.][]{Rauscher07, Rauscher14, Hirata20}. With BFE, charge accumulating in the bright central pixels is pushed into their neighbors, so a brighter source appears broader. This broadening is indistinguishable from the extended emission we aim to detect. Empirically, a brightness difference of only $\sim2$\,mag between a star and the quasar produces BFE residuals comparable to a host signal of $\sim5\%$. We therefore selected PSF stars of brightness comparable to the quasar. Even so, residual BFE differences can bias the host measurements in either direction. For example, if the PSF stars are more affected than the quasar, the model is too broad and over-subtracts the quasar, which can make a host appear undetected; this may contribute to the non-detection of J0313$-$1806 in F430M. Conversely, an unsubtracted excess in the quasar core produces a donut-shaped residual that mimics a compact host and leads to an overestimated stellar mass. These biases matter most for the compact hosts of J1007+2115 and J0313$-$1806, whose light lies largely within the region affected. Because the exposures in each bandpass are independent, the BFE-induced errors vary randomly from filter to filter, and the jumps between adjacent filters in our host SEDs should not be interpreted as intrinsic features. For this reason, we scale a fixed template to all filters jointly rather than fitting the SED shape, which averages over these filter-to-filter errors. A quantitative model of BFE and IPC within the reconstruction is left to future work.

For the MIRI observations, diffraction by the detector pixel grid and other detector-response effects add PSF structure beyond the telescope diffraction pattern \citep[e.g.][]{Argyriou23, Morrison23, Dicken24}, which further limits the accuracy of the F560W models.

Finally, the quasars have flatter spectral energy distributions than the stellar calibrators, so the effective PSF of a star is expected to be slightly narrower within a finite bandpass. Our \texttt{STPSF} models are weighted by the measured SED of each source, so this difference is partly included in the transfer. The medium-band filters further limit the effect, and we do not observe the residual pattern expected from a significant chromatic mismatch. Color mismatch is therefore not a dominant uncertainty in the present analysis.

\section{Conclusions}\label{sec:conclusion}

In this work, we develop \weave, an information-preserving Fourier-based reconstruction algorithm for combining undersampled JWST/NIRCam imaging in high-contrast studies of quasar host galaxies. Building on the linear framework of \citet{Lauer99}, \weave\ treats the individual dithered exposures as measurements of a common band-limited image at different detector phases, rather than combining them through spatial-domain reprojection. It reconstructs an oversampled image while accounting for non-ideal dither positions, geometric distortion, and per-pixel uncertainties, and it extends the original framework to the stronger undersampling and more complex PSF structure of JWST. We apply the same reconstruction to the quasar images and to the empirical PSF models, preserving the sharp spatial structure required for accurate PSF subtraction. The mathematical derivation and implementation of \weave\ will be presented in a subsequent paper (Y.~Liu et al., in prep.).

We apply this framework to JWST/NIRCam and MIRI imaging of the three $z\sim7.5$ quasars J1007+2115, J0313$-$1806, and J1342+0928 from GO~1764, together with additional F200W imaging of J0313$-$1806 from GO~5221. For each filter, we build the empirical PSF from field stars observed in the three quasar fields, supplemented by archival stars for F090W and F115W. We transfer each star to the quasar position using \texttt{STPSF} models combined with a convolution kernel fitted to the stars themselves, and then stack the corrected stars into the final PSF model. After subtracting the PSF from each quasar image, we fit the residual host emission with S\'ersic components where it is detected and place upper limits through annular photometry elsewhere. We then convert the host fluxes into template-scaled stellar masses using the host-galaxy SED of \citet{Marshall25}.

Our main science results are as follows:

\begin{enumerate}

    \item J1342+0928 shows the clearest evidence for extended continuum emission among the three quasars. Its host is detected in all five filters from F115W to F560W, with host-to-AGN flux ratios of $1.4$--$4.3\%$, and is described by a compact primary component and a clump to the north-east. The stellar emission is more compact than the [C~{\sc ii}]-emitting gas. The north-eastern component coincides with excess [O~{\sc iii}] emission near the nucleus in JWST/NIRSpec IFU data, which supports the interpretation that it is not an artifact of PSF subtraction.

    \item For J1007+2115 and J0313$-$1806, we detect compact host components with host-to-AGN flux ratios of $\sim1$--$6\%$ in the long-wavelength filters. These components have effective radii of only $\sim0.3$\,kpc and overlap with the first diffraction ring of the PSF, where PSF mismatch and the BFE dominate the systematic uncertainty. Their fluxes and colors should therefore be treated with caution.

    \item Using a template-scaled SED model, we infer host-galaxy stellar masses of $\log(M_\star/M_\odot)=10.17^{+0.17}_{-0.26}$, $10.09^{+0.10}_{-0.14}$, and $9.66^{+0.14}_{-0.20}$ for J1007+2115, J0313$-$1806, and J1342+0928, respectively, with an additional systematic uncertainty of $\sim0.3$\,dex from the template normalization.

    \item All three quasars have $M_\mathrm{BH}/M_\star\simeq0.13$--$0.22$, about three orders of magnitude above the local $M_\mathrm{BH}$--$M_\star$ relation of broad-line AGNs. These offsets exceed the estimated systematic uncertainties of both the black hole and stellar masses, although part of them may reflect the selection bias toward overmassive black holes in luminosity-selected samples.

    \item The stellar masses are comparable to the gas masses implied by ALMA dust continuum observations, and the hosts are forming stars at $\sim10^2$--$10^3\,M_\odot\,{\rm yr^{-1}}$. These systems may therefore represent an early phase in which rapid SMBH growth precedes the full buildup of the host galaxy.

\end{enumerate}

The current analysis remains limited by field-dependent PSF mismatch and detector effects near the first diffraction ring, which affect most strongly the compact hosts of J1007+2115 and J0313$-$1806. Future JWST programs with PSF-star observations matched in detector position and dither pattern, explicit modeling of the BFE, and spatially resolved IFU spectroscopy will be essential for confirming the morphologies and physical nature of these quasar host galaxies.


\begin{acknowledgments}

We thank Aaran~Barth, Xiaojing~Lin, and Yang~Sun for friendly and constructive discussions. 

This work is based on observations made with the National Aeronautics and Space Administration (NASA)/European Space Agency (ESA)/Canadian Space Agency (CSA) James Webb Space Telescope. The data were obtained from MAST at the Space Telescope Science Institute, which is operated by the Association of Universities for Research in Astronomy, Inc., under NASA contract NAS 5-03127 for JWST. These observations are associated with programs GO~1764 and GO~5221. The supplemental PSF stars in F090W and F115W are drawn from public observations of Guaranteed Time Observations (GTO) programs 1176, 1181, 1192, 1198, 1199, 1208, 1210, 1233, 1235, and 1237. Support for program JWST-GO-01764 was provided by NASA through a grant from the Space Telescope Science Institute, which is operated by the Association of Universities for Research in Astronomy, Inc., under NASA contract NAS 5-03127.

This research has made use of the NASA Astrophysics Data System.

\end{acknowledgments}





%
\facilities{JWST (NIRCam, MIRI)}


\software{astropy \citep{2013A&A...558A..33A,2018AJ....156..123A,2022ApJ...935..167A},
          numpy \citep{2020Natur.585..357H},
          scipy \citep{2020NaMet..17..261V},
          matplotlib \citep{2007CSE.....9...90H},
          emcee \citep{2013PASP..125..306F},
          photutils \citep{photutils},
          STPSF \citep{Perrin12,Perrin14},
          JWST Calibration Pipeline \citep{Bushouse22},
          drizzle \citep{Fruchter02},
          \weave\ (this work),
          \foxy\ (this work)
          }


\appendix


\section{Comparison between \weave\ and \drizzle}\label{app:comparison}

The \drizzle\ algorithm is a robust and widely used method for producing high-resolution images from dithered observations. It is flexible, intuitive, and well suited for general-purpose image mosaicking. Fourier-based methods, such as the method of \citet{Lauer99} and \weave, address a complementary goal: reconstructing the Nyquist-sampled, diffraction-limited image in a more information-preserving way, at the cost of stricter requirements on astrometry, sampling, and noise characterization. Here we compare these approaches in a representative case of dithered, undersampled PSF images with random subpixel offsets, photon noise, background noise, and small detector effects.

We simulated nine dithered F115W PSF images using \texttt{STPSF} \citep{Perrin12,Perrin14} package, each with a random dither position and $10^6$ photon counts, along with the ``ideal'' sample which has target oversampling and best-case noise level. Bandpass F115W is chosen because a factor-of-two oversampling is sufficient to Nyquist sample the diffraction-limited PSF in this idealized test. We include detector effects as available in \texttt{STPSF}, such as interpixel capacitance, and manually add photon noise and Gaussian background noise. As a reference, we also generate a directly sampled two-times oversampled \texttt{STPSF} image with the same noise level.

We compare \weave\ with \drizzle\ using two JWST-pipeline kernels: the standard square kernel and the \texttt{lanczos2} kernel. The square kernel represents a common robust choice, while \texttt{lanczos2} provides a sharper reconstruction. For \drizzle, we provide the input pixel values and their sky positions in the standard way. For \weave, we also provide the error map, allowing noisier pixels to receive lower weights.

\begin{figure*}[htp!]
    \centering
    \includegraphics[width=\textwidth]{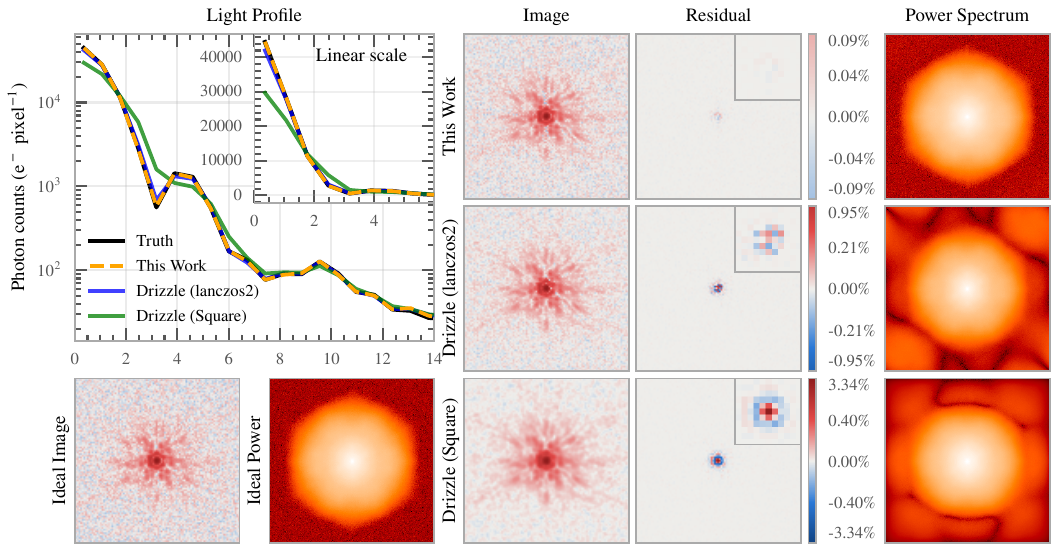}
    \caption{
    Comparison between \weave\ and \drizzle\ using simulated undersampled JWST/NIRCam F115W PSF images. The upper left plot shows the azimuthally averaged light profiles of the ideal reference image (Truth), the \weave\ reconstruction (This Work), and the two \drizzle\ reconstructions with two kernel choices (Drizzle lanczos2/Square). Each image is cut to 101 pixels (1.57\,arcsec). The inset shows the same profiles on a linear scale. The lower-left panels show the ideal reference image, generated directly with matching oversampling and noise level, and its Fourier power spectrum. The right side shows a $3\times3$ comparison grid: from top to bottom, the rows correspond to the \weave\ reconstruction, the \drizzle\ reconstruction with the \texttt{lanczos2} kernel, and the \drizzle\ reconstruction with the standard square kernel; from left to right, the columns show the arcsinh-scaled reconstructed image, the arcsinh-scaled residual relative to the sum of the ideal reference image, and the Fourier power spectrum. Each residual panel has an embedded close-up view of 11 pixels to demonstrate the accuracy at the central pixels. All residual images use the same colormap and stretch, with the color limits set by the minimum and maximum residual values in each image. 
    \label{fig:compare_stpsf}
    }
\end{figure*}

The results are summarized in Figure~\ref{fig:compare_stpsf}. The \weave\ reconstruction and the \texttt{lanczos2}-kernel \drizzle\ image both recover a sharp PSF core and visually less correlated background structure. The square-kernel \drizzle\ image is smoother in both the PSF and the background, as expected for a more conservative resampling kernel. The diffraction spikes have comparable apparent depths in all reconstructions, indicating that sharper reconstruction does not increase the intrinsic depth of the data: high-frequency signal and high-frequency noise are both preserved.

The residual maps show that \weave\ reconstructs the PSF pattern with very small systematic errors, reaching a relative residual of $\lesssim0.1\%$ of the total flux in this idealized test. The \drizzle\ reconstructions show larger residuals, with maximum deviations at the level of $\sim2\%$ of the total flux. For the square kernel, the residuals are dominated by smoothing from the resampling kernel. For \texttt{lanczos2}, the residuals are smaller and more localized, but still reflect photon-noise propagation and interpolation effects near the bright PSF core.

The power spectra further highlight the difference between the methods. For a diffraction-limited PSF, the power spectrum traces the optical transfer function (OTF), and therefore reflects the telescope aperture structure. In \weave, alias cancellation is performed directly in the Fourier domain, preserving the diffraction-limited spatial-frequency structure. The \texttt{lanczos2} result recovers much of this structure, although residual aliasing remains visible. The square-kernel result attenuates the high-frequency OTF structure more strongly.

The radial light profiles show the same trend in spatial domain. \weave\ closely follows the reference profile from the PSF core through the first diffraction minimum and first diffraction ring. The \texttt{lanczos2} profile performs similarly overall, but shows mild smoothing near the central core and first diffraction ring. The square-kernel profile shows the largest deviation from the reference. These tests suggest that \weave\ is particularly useful for PSF-sensitive applications, while \drizzle\ remains a robust and flexible default choice for general image mosaicking.

\section{Full multi-wavelength decomposition results for three quasars}
\label{sec:decomposition}

\begin{figure*}[p]
    \centering
    \includegraphics[width=\textwidth]{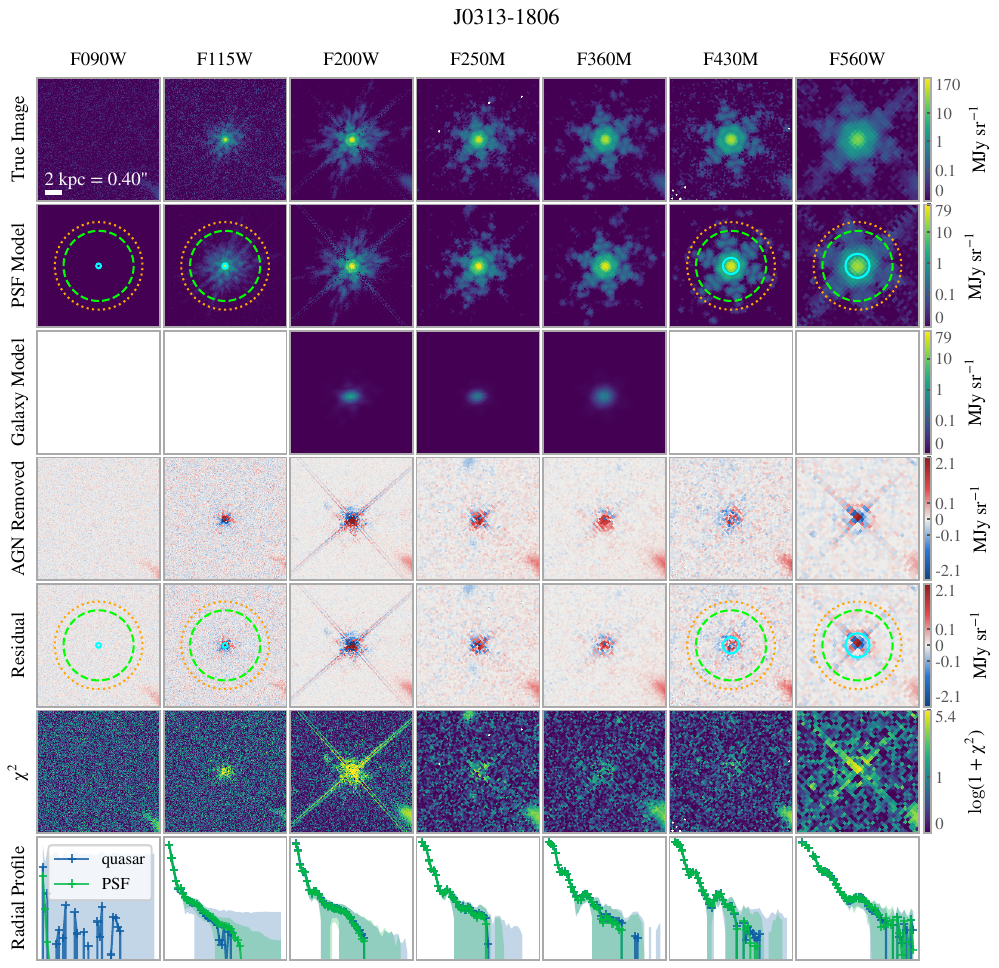} 
    \caption{
    Image decomposition of J0313$-$1806 in a cutout of 14\,kpc ($\sim2\farcs8$) on a side. North is up and east is to the left. From top to bottom, the rows show: the reconstructed quasar image; the fitted point-source (PSF) model; the fitted S\'ersic components; the image after subtracting the point source; the residual after subtracting both the point source and the S\'ersic components, with red indicating positive and blue negative residuals; the $\chi^2$ map of the residual; and the radial surface-brightness profiles of the quasar image and the PSF model, where the shaded regions show the uncertainty derived from the pixel variance within each radial bin. The host galaxy is fitted with a S\'ersic component in F200W, F250M, and F360M, offset by $\sim0.4$\,kpc toward the south-east of the quasar; the galaxy-model panels of the other filters are left blank. In F090W, F115W, F430M, and F560W, where the host component is unconstrained, the cyan solid, green dashed, and orange dotted circles mark the central mask at $1.2\times\mathrm{FWHM}$, the 4\,kpc outer radius of the photometry aperture, and the outer edge of the 4--5\,kpc background annulus used to derive the host-galaxy upper limits. The F200W image is from GO~5221 and shows stronger residual fluctuations because its dither pattern does not preserve PSF stability across exposures.
    \label{fig:J0313fit}
    }
\end{figure*}

\begin{figure*}[p]
    \centering
    \includegraphics[width=\textwidth]{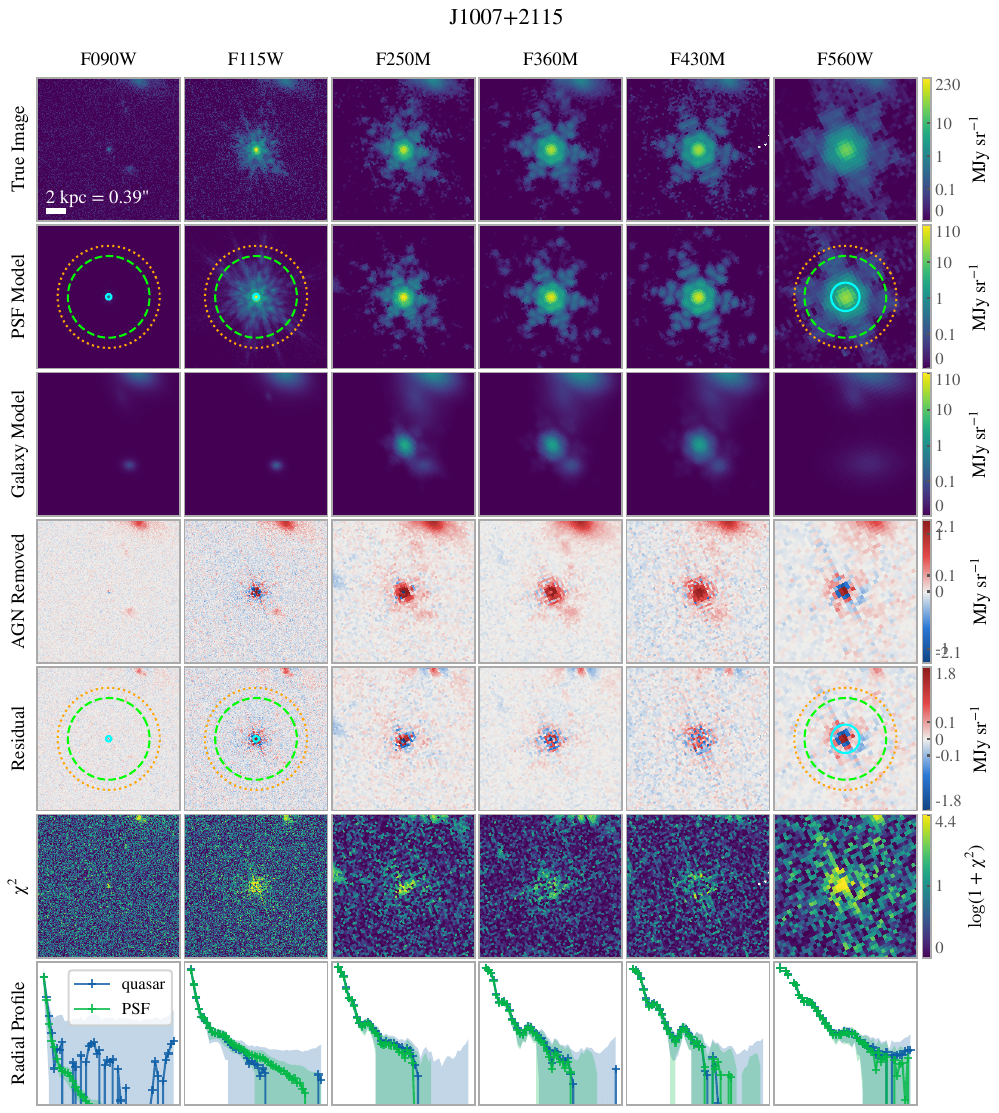} 
    \caption{
    Image decomposition of J1007+2115, with rows and symbols as in Figure~\ref{fig:J0313fit}. The S\'ersic components include the host galaxy, fitted in F250M, F360M, and F430M, and two foreground galaxies to the north and south-west, which are excluded from the host-galaxy measurement. The annular apertures used for the upper limits are shown in F090W, F115W, and F560W.
    \label{fig:J1007fit}
    }
\end{figure*}

\begin{figure*}[p]
    \centering
    \includegraphics[width=\textwidth]{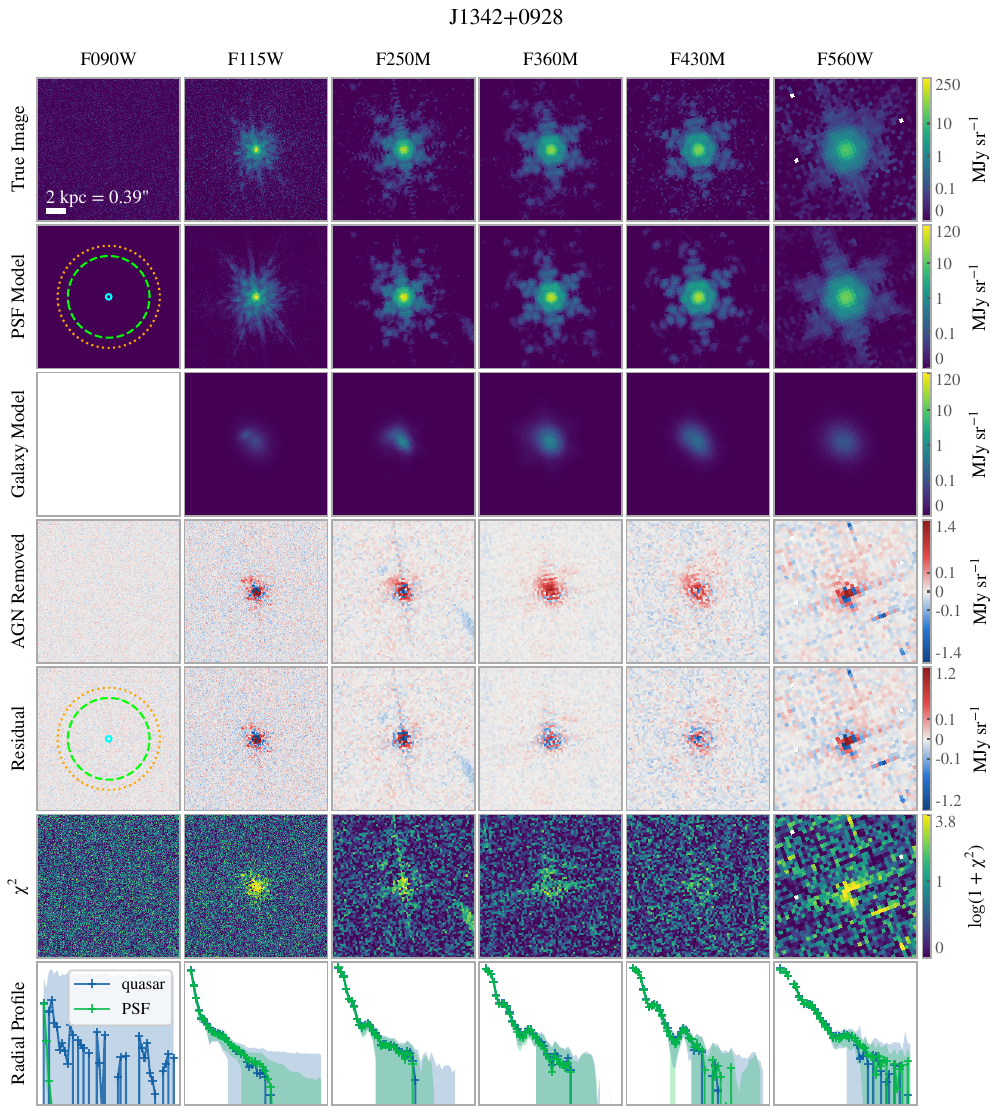} 
    \caption{
    Image decomposition of J1342+0928, with rows and symbols as in Figure~\ref{fig:J0313fit}. The S\'ersic model consists of two host components, a primary component offset by $\sim0.3$\,kpc from the quasar and a clump at $\sim1.4$\,kpc, fitted jointly with the point source in F115W, F250M, F360M, F430M, and F560W. The annular aperture used for the upper limit is shown only in F090W, where the quasar itself is not detected.
    \label{fig:J1342fit}
    }
\end{figure*}

Figures~\ref{fig:J0313fit}, \ref{fig:J1007fit}, and \ref{fig:J1342fit} present the PSF subtraction and host-galaxy fitting results for the three quasars. Unlike in the rest of the paper, these figures are ordered by right ascension, so that the full panel description is given with the figure of J0313$-$1806 and no figure exceeds the page height together with its caption. The galaxy-model row is shown only for filters in which a host galaxy or a foreground galaxy is fitted parametrically. For filters without a parametric host-galaxy fit, we instead overplot the apertures used for the annular photometry from which the host-galaxy upper limits are derived: the inner mask at $1.2\times\mathrm{FWHM}$, the 4\,kpc outer radius, and the 4--5\,kpc background annulus.


\clearpage


\bibliography{sample702}{}
\bibliographystyle{aasjournalv7.1}



\end{document}